\PassOptionsToPackage{compress}{natbib}
\documentclass[review]{elsarticle}

\usepackage[utf8]{inputenc}
\usepackage[T1]{fontenc}
\usepackage{tgtermes}
\usepackage{lineno,hyperref,pifont,geometry,fleqn,graphicx,makeidx,fancyhdr,multirow,verbatim,amsmath,amsthm,amssymb,float,array,subfloat,epstopdf,subfig,upgreek,appendix,placeins,xcolor}
\modulolinenumbers[5]

\journal{Journal of Instrumentation}

\begin{document}

\begin{frontmatter}

\title{A Survey of Impact Ionization Models for the Temperature Effects on Low-Gain Avalanche Diode Sensors}


\author[d,e]{T. Peltola\corref{cor2}}
\ead{timo.peltola@vtt.fi}
\author[e]{M. Harris}
\author[e]{Z. Leon-Guerrero}
\author[e]{N. Akchurin}
\author[e]{C. Madrid}
\address[d]{VTT Technical Research Centre of Finland Ltd., Tietotie 3, 02150 Espoo, Finland}
\address[e]{Department of Physics and Astronomy, Texas Tech University, Lubbock, 79409 Texas, United States}
\cortext[cor2]{Corresponding author}




\begin{abstract}
\label{Abstract}
%
Low Gain Avalanche Diodes (LGAD) are silicon sensors capable of achieving excellent timing resolution due
to their characteristic internal avalanche mechanism for signal amplification. Detectors based on LGAD technology 
play an essential role in High Energy and Nuclear Physics experiments, among other applications. A capacitively-coupled LGAD
sensor (AC-LGAD) 
improves the granularity of the electrodes,
and thus the spatial resolution, without decreasing the active area fraction. This is realized by a gain layer
which is implanted over the entire sensor area, while the signal is read out via 
AC-coupled pads or strips. 
However, the performance of LGAD is strongly affected
by environmental factors such as temperature. 
Understanding the evolution of the response
of LGAD sensors as a function of these environmental parameters is therefore essential for any application.
This paper presents a numerical TCAD-simulation study of the temperature effects on the avalanche onset in both LGADs and AC-LGADs with varied
epitaxial layer thicknesses. 
Six impact ionization models, namely van Overstraeten-de Man, Okuto-Crowell, Lackner, University of Bologna, New Bologna and Massey, were compared using breakdown voltage, 
charge collection, and spatial distributions of impact ionization and electric field.
%
The room-temperature gains were 
significantly varied among the models
and were found to 
reflect the differences in peak impact ionization and electric fields in the vicinity of the $pn$-junction. 
The 
temperature dependence of 
breakdown voltage displayed influence from 
readout-implant's peak doping, indicating higher temperature sensitivity for LGADs. 
%
The study shows that in the modeling of temperature dependence of 
breakdown voltage in both LGAD and AC-LGAD sensors of varied epitaxial thicknesses, Massey model is the most accurate in reproducing experimental data. 

\end{abstract}

%
\end{frontmatter}


\newpage
\section{Introduction}
\label{Introduction}
As future colliders move to higher energy and increased luminosity, with increased particle occupancy, 4D (spatial and temporal) tracking systems become essential to maintain the required particle reconstruction efficiency by improved pile-up discrimination. 
Tracking detectors capable of achieving $\mathcal{O}(10~\textrm{ps})$ timing resolution and $\mathcal{O}(10~\upmu\textrm{m})$ spatial resolution are needed for several proposed future colliders with high luminosity environments, including the future circular hadron collider (FCC-hh) and FCC-ee, muon colliders, and the Electron--Ion Collider (EIC).

A breakthrough in 4D tracking detector technology in recent years has been the development of silicon (Si) based sensors such as 
Low Gain Avalanche Diodes (LGADs) \cite{Sadro2013,Moffat2018}, which are quickly becoming the technology of choice for 
applications in High Energy Physics \cite{ATLAS,Phase2_LGAD} and Nuclear Physics \cite{Khalek2022}. An LGAD is a sensor implemented with an avalanche mechanism for signal amplification, 
realized by a $p^+$ layer implanted under an $n^{+}$ readout implant. 
The $pn$-junction 
acts as the gain layer (with typical gains 
in the range of 10--100), creating a high electric field that is sufficient to initiate avalanche multiplication of the drifting electrons. As 
the signal shape is mainly governed by the hole-drift toward the backplane, reducing the active thickness of an LGAD sensor results in faster signal rise time and shorter collection time. 
With typical active thicknesses $\leq50~\upmu\textrm{m}$ considered for 4D tracking applications, gain is a critical feature of LGAD sensors for 
high signal-to-noise ratio.

Capacitively-coupled LGAD sensor (AC-LGAD or Resistive AC-coupled Silicon Detector (RSD)) improves the granularity of the electrodes, and thus the spatial resolution, without decreasing the active area fraction. This is realized by a gain layer which is implanted over the entire sensor area, while the signal is read out via 
pads or strips, AC-coupled to silicon with an insulating oxide layer. 
High spatial resolution of a particle hit is enabled via charge sharing that provides 100\% fill factor. 
The key to controlling charge sharing is a precisely tuned $n$-resistive layer, which is significantly less doped than the $n^{+}$ layer in a standard LGAD to provide the high resistivity needed for charge sharing \cite{Ott2023}. These sensors have demonstrated timing resolutions of 30 ps or better
and 5--30 $\upmu\textrm{m}$ spatial resolution (for a pitch range of about $100-500~\upmu\textrm{m}$), 
making them promising candidates for 4D-tracking \cite{Wada2019,Onaru2021,Heller2022,Madrid2023,Richter2024,Kita2024,Regnery2025,Dutta2025}. 
%
%

The internal gain mechanism introduces additional challenges to the sensor operation, like limited radiation hardness, gain suppression, sensitivity to humidity and temperature ($T$) dependence of the avalanche onset. 
The latter is due to increasing phonon scattering 
with temperature that leads to reduced mean free path and 
drift velocity of the charge carriers that, as a result, lack the momentum to generate secondary ionization. Thus, higher and lower operating voltage is needed to produce the required electric field 
for avalanche onset at elevated and decreased $T$, respectively. 
In addition to High Energy and Nuclear Physics, 
LGADs and AC-LGADs are expected to be utilized in a variety of applications 
in space science, radiation therapy, fusion plasma diagnostics, light source experiments and ion spectroscopy, 
where the sensors will be operated in 
varied environmental conditions. 
Therefore understanding, predicting and modeling temperature dependence of the avalanche onset is essential. 

TCAD simulations 
are in essential role in the 
development of LGAD devices, 
as they are applied to optimize the design parameters, verify and interpret experimental results and predict the expected performance. 
This paper presents a TCAD simulation study of the temperature effects on the avalanche onset monitored from the breakdown voltage ($V_\textrm{bd}$) in the current-voltage ($IV$) characteristics of both AC-LGADs and LGADs with varied
epitaxial layer thicknesses.
Since an accurate model of impact ionization in the sensor gain layer is critical for the modeling of any device with internal avalanche mechanism, a survey study of six impact ionization models 
(published between 1970 and 2006) was conducted. Model validation testing involved two main approaches: identical gain layer doping profiles or fixed $V_\textrm{bd}$ at room temperature between the models. 

%
The paper is arranged by first introducing the 
impact ionization models, along with the 
simulation setup in Sections~\ref{models} and~\ref{setup}, respectively. 
The results in Section~\ref{simulations} begin with the investigation of the performance of the impact ionization models with respect to measured results for an AC-LGAD at room temperature 
in Section~\ref{Results_295K}. This is followed in Section~\ref{Vbd_T} by the temperature dependence study of 
$V_\textrm{bd}$ between the models and experimental data 
for both AC-LGADs and LGADs with varied active thicknesses. 
Finally, 
observations on the survey results with respect to previous studies 
are discussed in Section~\ref{Discussion}, while summary and conclusions are given in Section~\ref{Summary}.
\section{Impact ionization models}
\label{models}
The six impact ionization models surveyed in this study are van Overstraeten-de Man \cite{vO1970}, Okuto-Crowell \cite{Okuto1975}, Lackner \cite{Lackner1991}, 
University of Bologna \cite{UniBo_1_1999,UniBo_2_2002}, New Bologna \cite{UniBo2_2002,UniBo2_2004,UniBo2_2004_2,UniBo2005} 
and Massey \cite{Massey2006}. 
Each model has characteristic electron and hole ionization coefficients
$\alpha_{n,p}$ [$\textrm{cm}^{-1}$], which is the reciprocal of the mean free path. When the width of a space charge region is greater than the mean free path between two ionizing impacts, charge multiplication occurs above threshold electric field strength and the generation rate can be expressed as \cite{SentDevUG,Ferrero2021}
\begin{linenomath}
\begin{equation}\label{eq1}
G_\textrm{aval}=\frac{1}{q}\left(\alpha_{n}(E)|\vec{J}_{n}|+\alpha_{p}(E)|\vec{J}_{p}|\right)=\alpha_{n}(E)n|\vec{v}_{n}|+\alpha_{p}(E)p|\vec{v}_{p}|,
\end{equation}
where $q$ is the charge, $E$ is the strength of the electric field, $\vec{J}_{n,p}$ are the electron and hole current density vectors, $n$ and $p$ their concentrations and $\vec{v}_{n,p}$ charge carrier drift velocities. In the following descriptions of the models, the calibration temperature ranges are stated when known.
\end{linenomath}
\subsection{van Overstraeten-de Man model} 
The van Overstraeten-de Man model (vO, van Overstraeten) 
applies to electric fields $E=(1.75-6)\times10^5$ V/cm 
with a formalism that is based on the Chynoweth law \cite{Chyno1958}
\begin{linenomath}
\begin{equation}\label{eq_vO1}
\alpha_{n,p}^\textrm{vO}(E)={\gamma}A_{n,p}^\textrm{vO}\exp\left(-\gamma\frac{B_{n,p}^\textrm{vO}}{E}\right),
\end{equation}
with
\begin{equation}\label{eq_vO2}
\gamma=\frac{\textrm{tanh}\left(\frac{\hbar\omega_\textrm{op}}{2k_\textrm{B}T_0}\right)}{\textrm{tanh}\left(\frac{\hbar\omega_\textrm{op}}{2k_\textrm{B}T}\right)},
\end{equation}
where $T_0=300~\textrm{K}$ and $\hbar\omega_\textrm{op}=0.063~\textrm{eV}$ is the optical phonon energy in silicon. The factor $\gamma$ 
describes the temperature dependence of the phonon gas against which the carriers are accelerated. The parameters of the model are
\begin{equation}\label{eq_vO3}
\begin{aligned}
&A_{n}^\textrm{vO}=7.030\times10^{5}~\textrm{cm}^{-1}\\ 
&B_{n}^\textrm{vO}=1.231\times10^{6}~\textrm{V}\textrm{cm}^{-1},
\end{aligned}
\end{equation}
and
\begin{equation}\label{eq_vO4}
\begin{aligned}
\left.
\begin{array}{rl}
&A_{p}^\textrm{vO}=1.582\times10^{6}~\textrm{cm}^{-1}\\%
&B_{p}^\textrm{vO}=2.036\times10^{6}~\textrm{V}\textrm{cm}^{-1}
\end{array}
\right\} &\text{ for } E < 4\times10^5~\textrm{V/cm}\\
\left.
\begin{array}{rl}
&A_{p}^\textrm{vO}=6.710\times10^{5}~\textrm{cm}^{-1}\\%
&B_{p}^\textrm{vO}=1.693\times10^{6}~\textrm{V}\textrm{cm}^{-1}
\end{array}
\right\} &\text{ for } E > 4\times10^5~\textrm{V/cm}.
\end{aligned}
\end{equation}
%
\subsection{Okuto-Crowell Model} 
The empirical Okuto-Crowell model (O-C, Okuto) applies to $E=(1-10)\times10^5$ V/cm:
\begin{equation}\label{eq_Okuto1}
\alpha_{n,p}^\textrm{O-C}(E)=A_{n,p}^\textrm{O-C}\left(1+(T-T_0)C_{n,p}^\textrm{O-C}\right)E\exp\left[-\left(\frac{B_{n,p}^\textrm{O-C}[1+(T-T_0)D_{n,p}^\textrm{O-C}]}{E}\right)^2\right],
\end{equation}
with parameters
\begin{equation}\label{eq_Okuto2}
\begin{aligned}
&A_{n}^\textrm{O-C}=0.426~\textrm{V}^{-1}, A_{p}^\textrm{O-C}=0.243~\textrm{V}^{-1}\\%
&B_{n}^\textrm{O-C}=4.81\times10^{5}~\textrm{V}\textrm{cm}^{-1}, B_{p}^\textrm{O-C}=6.53\times10^{5}~\textrm{V}\textrm{cm}^{-1}\\%
&C_{n}^\textrm{O-C}=3.05\times10^{-4}~\textrm{K}^{-1}, C_{p}^\textrm{O-C}=5.35\times10^{-4}~\textrm{K}^{-1}\\%
&D_{n}^\textrm{O-C}=6.86\times10^{-4}~\textrm{K}^{-1}, D_{p}^\textrm{O-C}=5.67\times10^{-4}~\textrm{K}^{-1}.%
\end{aligned}
\end{equation}
%
\subsection{Lackner Model} 
The Lackner model (Lac) introduces 
a modification to the Chynoweth law assuming stationary conditions for the ionization rate, and applies to $E=(1-10)\times10^5$ V/cm:
\begin{equation}\label{eq_Lac1}
\alpha_{n,p}^\textrm{Lac}(E)=\frac{{\gamma}A_{n,p}^\textrm{Lac}}{Z}\exp\left(-\frac{{\gamma}B_{n,p}^\textrm{Lac}}{E}\right),
\end{equation}
with
\begin{equation}\label{eq_Lac2}
Z=1+\frac{{\gamma}B_{n}^\textrm{Lac}}{E}\exp\left(-\frac{{\gamma}B_{n}^\textrm{Lac}}{E}\right)+\frac{{\gamma}B_{p}^\textrm{Lac}}{E}\exp\left(-\frac{{\gamma}B_{p}^\textrm{Lac}}{E}\right),
\end{equation}
where $\gamma$ is from Eq.~\ref{eq_vO2}, and parameters
\begin{equation}\label{eq_Lac3}
\begin{aligned}
&A_{n}^\textrm{Lac}=1.316\times10^{6}~\textrm{cm}^{-1}, A_{p}^\textrm{Lac}=1.818\times10^{6}~\textrm{cm}^{-1}\\%
&B_{n}^\textrm{Lac}=1.474\times10^{6}~\textrm{V}\textrm{cm}^{-1}, B_{p}^\textrm{Lac}=2.036\times10^{6}~\textrm{V}\textrm{cm}^{-1}.%
\end{aligned}
\end{equation}
%
\subsection{University of Bologna and New Bologna Models} 
The University of Bologna model (UB1, Bologna) was calibrated for an extended temperature range of $298-673$ K ($25-400^{\circ}$ C), and applies to $E=(0.5-6)\times10^5$ V/cm:
%
\begin{equation}\label{eq_UniBo1}
\alpha_{n,p}^\textrm{UB}(E,T)=\frac{E}{A_{n,p}^\textrm{UB1,2}(T)+B_{n,p}^\textrm{UB1,2}(T)\exp\left[\frac{D_{n,p}^\textrm{UB1,2}(T)}{E+C_{n,p}^\textrm{UB1,2}(T)}\right]},
\end{equation}
with parameters
\begin{equation}\label{eq_Unibo2}
\begin{aligned}
&A_{n}^\textrm{UB1}(T)=(4.3383-2.42\times10^{-12}t^{4.1233})~\textrm{V}, A_{p}^\textrm{UB1}(T)=(2.376+1.033\times10^{-2}t)~\textrm{V}\\%
&B_{n}^\textrm{UB1}=0.235~\textrm{V}, B_{p}^\textrm{UB1}(T)=(0.17714\exp^{-2.178\times10^{-3}t})~\textrm{V},%
\end{aligned}
\end{equation}
and
\begin{equation}\label{eq_Unibo2b}
\begin{aligned}
&C_{n}^\textrm{UB1}(T)=(1.6831\times10^4+4.3796t+0.13005t^2)~\textrm{V}\textrm{cm}^{-1}\\%
&C_{p}^\textrm{UB1}(T)=9.47\times10^{-3}t^{2.4924}~\textrm{V}\textrm{cm}^{-1},%
\end{aligned}
\end{equation}
and 
\begin{equation}\label{eq_Unibo2c}
\begin{aligned}
&D_{n}^\textrm{UB1}(T)=(1.2337\times10^6+1.2039\times10^3t+0.56703t^2)~\textrm{V}\textrm{cm}^{-1}\\%
&D_{p}^\textrm{UB1}(T)=(1.4043\times10^6+2.9744\times10^3t+1.4829t^2)~\textrm{V}\textrm{cm}^{-1},%
\end{aligned}
\end{equation}
where $t=T/1~\textrm{K}$. 

The new University of Bologna model (UB2, New Bologna) 
was further calibrated up to 773 K (500$^{\circ}$ C) and applies to 
the same $E$-range as the original model. New Bologna model follows Eq.~\ref{eq_UniBo1} with parameters
%
%
\begin{equation}\label{eq_Unibo2_1}
\begin{aligned}
&A_{n,p}^\textrm{UB2}(T)=\sum\limits_{k=0}^{3} a_k\left(\frac{T}{1~\textrm{K}}\right)^k, B_{n,p}^\textrm{UB2}(T)=\sum\limits_{k=0}^{10} b_k\left(\frac{T}{1~\textrm{K}}\right)^k\\%
&C_{n,p}^\textrm{UB2}=\sum\limits_{k=0}^{3} c_k\left(\frac{T}{1~\textrm{K}}\right)^k, D_{n,p}^\textrm{UB2}(T)=\sum\limits_{k=0}^{3} d_k\left(\frac{T}{1~\textrm{K}}\right)^k.%
\end{aligned}
\end{equation}
The values of $a_k$, $b_k$, $c_k$ and $d_k$ are given 
in~\ref{App1}.
\end{linenomath}
%
\subsection{Massey model} 
The Massey model (Mas) was parameterized in an extended form of Chynoweth's expression within $T$-range of $15-420$ K (-$258-147^{\circ}$ C), and applies to $E=(2-8)\times10^5$ V/cm: 
\begin{linenomath}
\begin{equation}\label{eq_Mas1}
\alpha_{n,p}^\textrm{Mas}(E)=A_{n,p}^\textrm{Mas}\exp\left(-\frac{B_{n,p}^\textrm{Mas}(T)}{E}\right),
\end{equation}
with
\begin{equation}\label{eq_Mas2}
B_{n,p}^\textrm{Mas}=C_{n,p}^\textrm{Mas}+D_{n,p}^\textrm{Mas}T, 
\end{equation}
and parameters
\begin{equation}\label{eq_Mas3}
\begin{aligned}
&A_{n}^\textrm{Mas}=4.43\times10^{5}~\textrm{cm}^{-1}, A_{p}^\textrm{Mas}=1.13\times10^{6}~\textrm{cm}^{-1}\\%
&C_{n}^\textrm{Mas}=9.66\times10^{5}~\textrm{V}\textrm{cm}^{-1}, C_{p}^\textrm{Mas}=1.71\times10^{6}~\textrm{V}\textrm{cm}^{-1}\\%
&D_{n}^\textrm{Mas}=4.99\times10^{2}~\textrm{V}\textrm{cm}^{-1}\textrm{K}^{-1}, D_{p}^\textrm{Mas}=1.09\times10^{3}~\textrm{V}\textrm{cm}^{-1}\textrm{K}^{-1}.\\%
\end{aligned}
\end{equation}
\end{linenomath}

\section{Simulation setup and parameters}
\label{setup}
The two-dimensional numerical simulations were carried out using the Synopsys Sentaurus\footnote{http://www.synopsys.com} finite-element Technology Computer-Aided Design (TCAD) software framework. All other investigated impact ionization models were inherent to the Sentaurus libraries (with van Overstraeten as the default model), except Massey which needed to be implemented using 
custom-written C$\texttt{++}$ code that was accessed via a {\it Physical Model Interface}. The simulations applied Fermi-statistics and the driving force for the impact ionization was set to be provided by the parallel electric field\footnote{These are relevant parameters for reproducing the results presented in this study.}. 
%

\begin{figure}[htb!]
\centering
\subfloat[2D-device.]{\includegraphics[width=.31\textwidth]{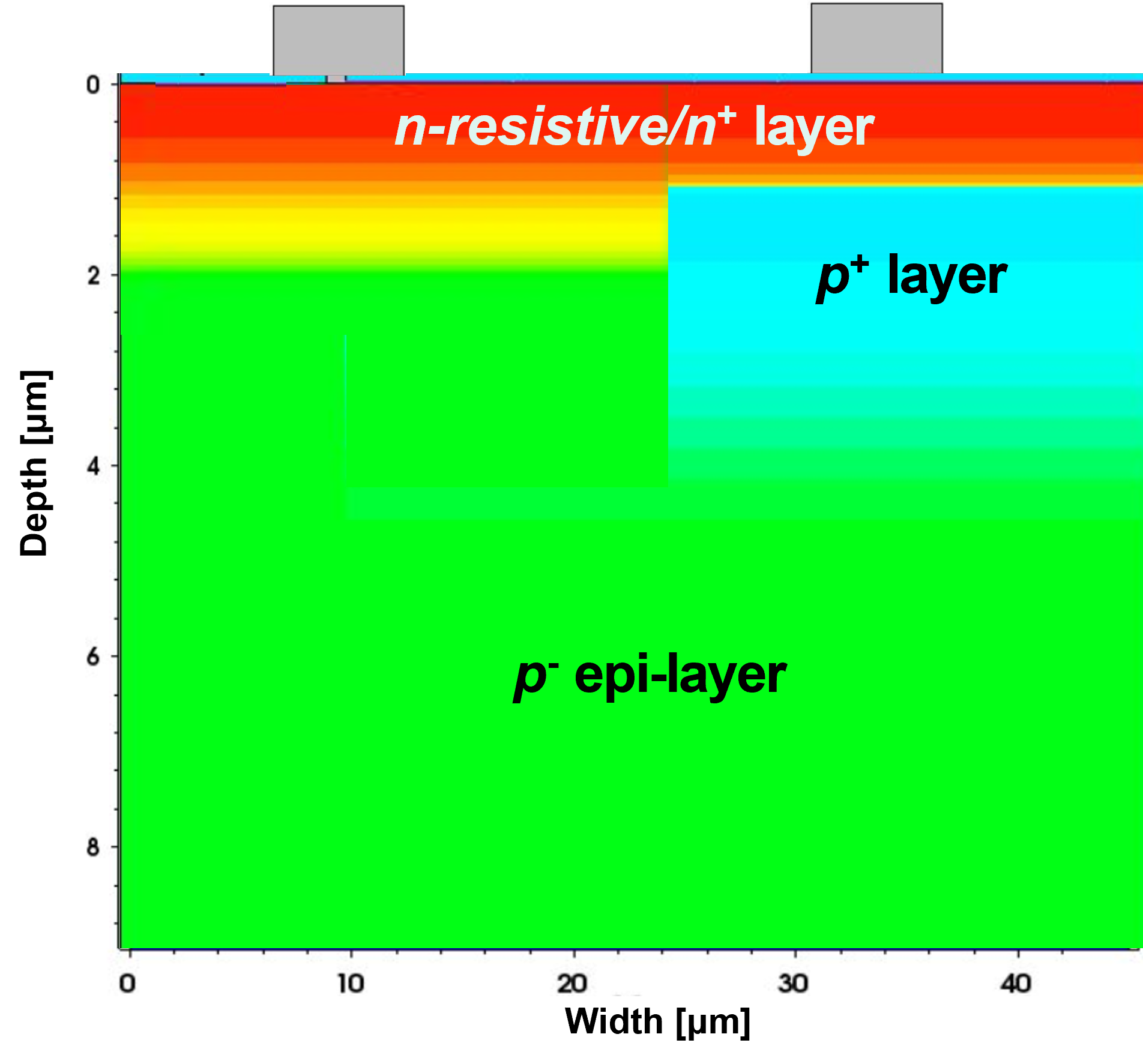}\label{2D_LGAD}}\hspace{5mm}%
\subfloat[AC-LGAD.]{\includegraphics[width=.49\textwidth]{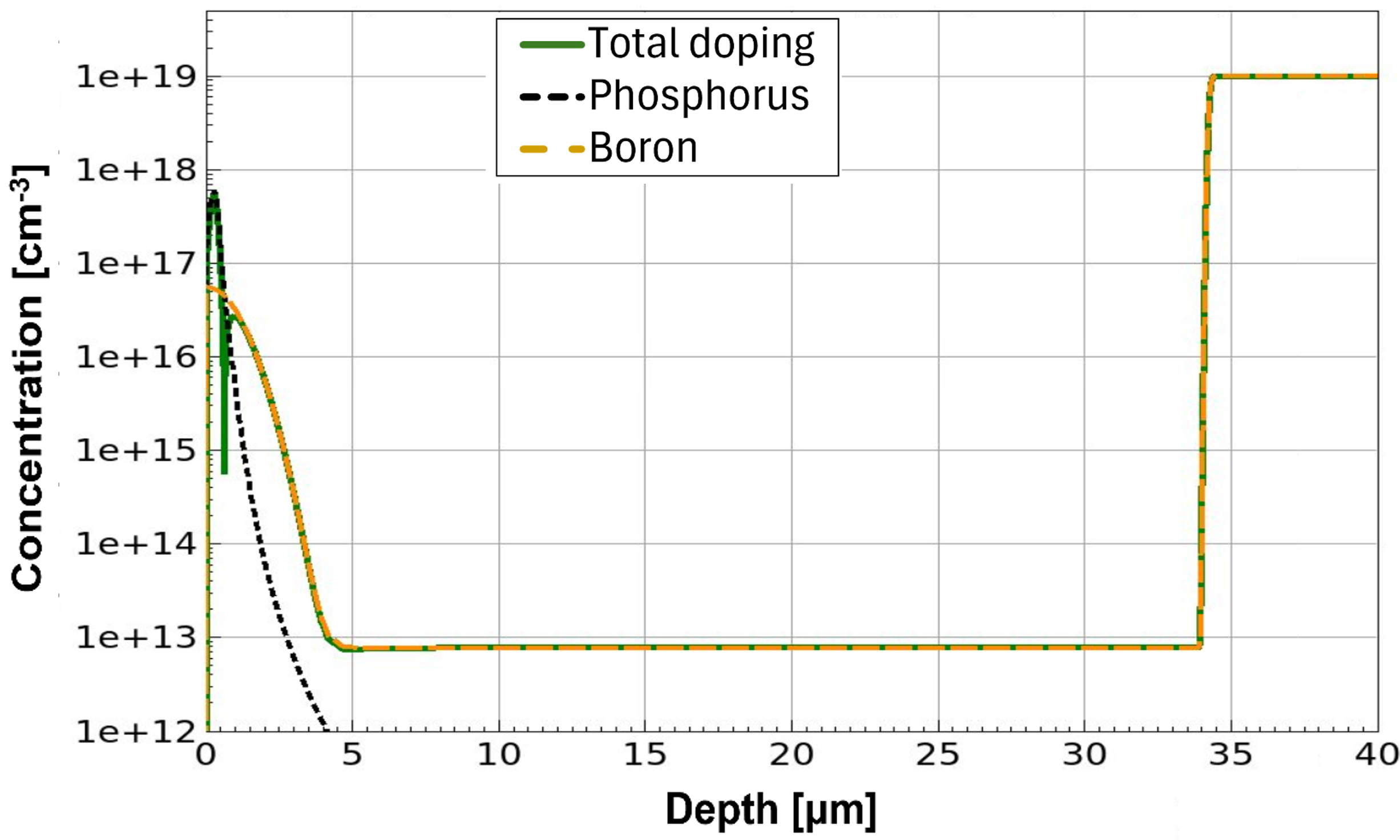}\label{LGADdoping}}\\
\subfloat[AC-LGAD.]{\includegraphics[width=.49\textwidth]{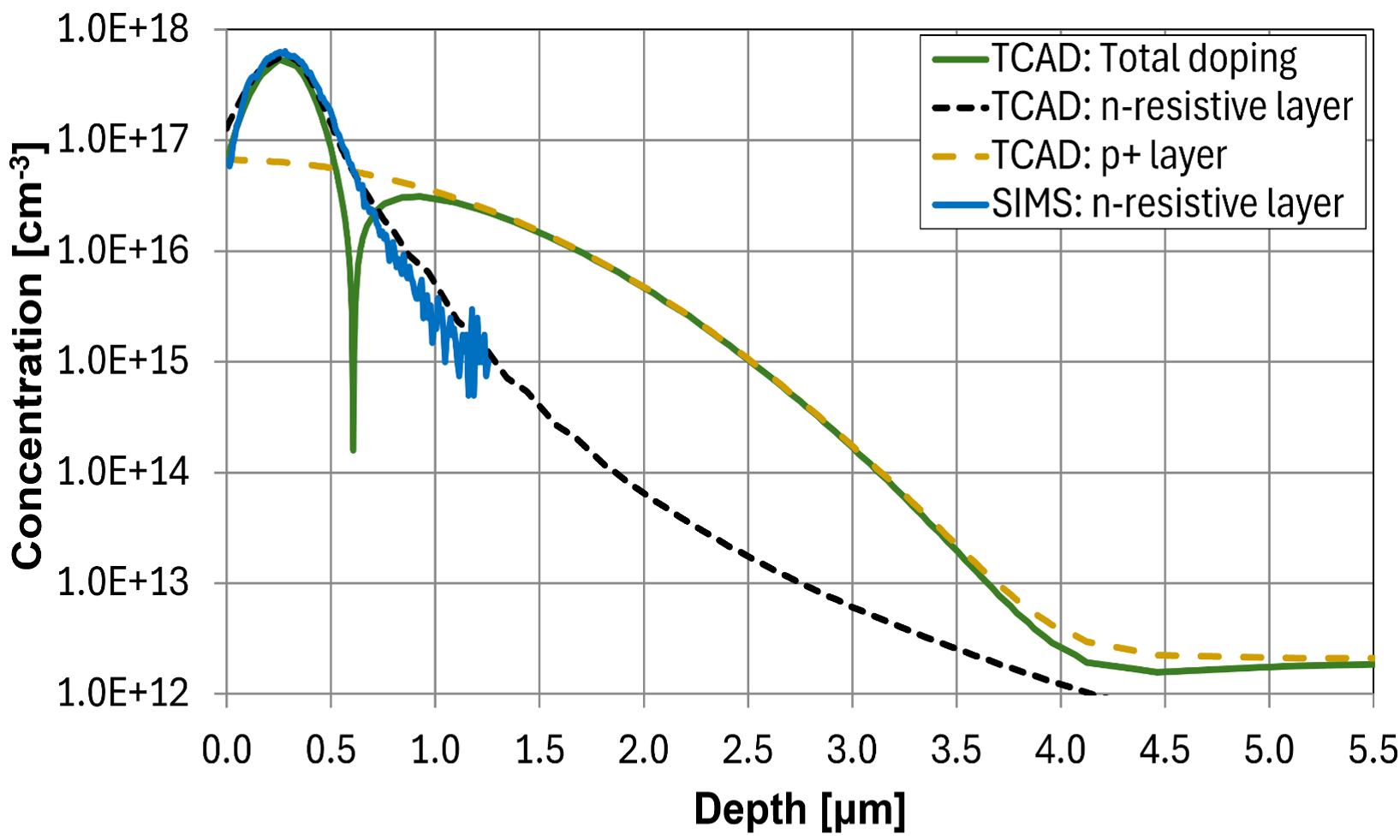}\label{gainL30}}\hspace{1mm}%
\subfloat[LGAD.]{\includegraphics[width=.49\textwidth]{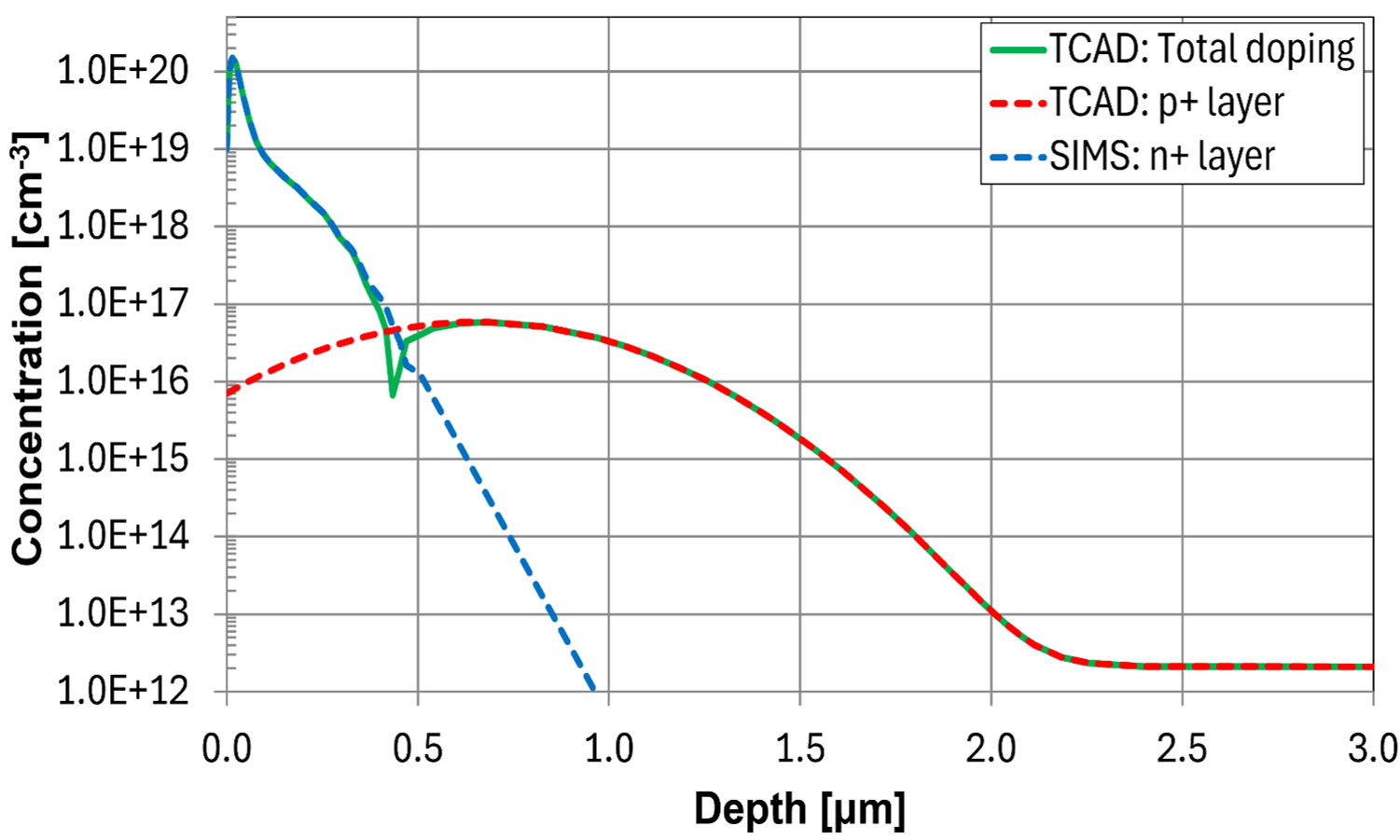}\label{gainL50}}%
\caption{\small (a) Front surface features of the modeled 2D-structure with aluminum contacts (gray) for biasing (left) and charge collection (right), and gain layer at $\textrm{width}~{\geq}~25~\mu\textrm{m}$. (b)  
Doping concentrations of a $p$-type AC-LGAD with the gain layer at $\leq4~\upmu\textrm{m}$, 30-$\upmu\textrm{m}$ thick epitaxial layer and the backplane $p^{++}$-substrate at $\geq34~\upmu\textrm{m}$. 
(c) Gain layer details: SIMS-measured $n$-resistive layer reproduced by process simulation, analytical $p^+$ layer with a Gaussian decay and the resulting total doping profile. 
(d) Total doping profile, SIMS-measured $n^+$ layer and an analytical $p^+$ layer for an LGAD with $50~\upmu\textrm{m}$-thick epi-layer. The profile of $n^+$ layer below $10^{16}~\textrm{cm}^{-3}$ is an extrapolation due to the range limit of the SIMS method. 
}
\label{LGAD_TCAD_doping}
\end{figure}

To model the electrical and charge collection characteristics as well as the 
temperature dependence of the 
breakdown voltage ($V_\textrm{bd}$) of an 
AC-LGAD, 
a sensor structure and doping profiles, displayed in Figures~\ref{2D_LGAD} and~\ref{LGADdoping}, respectively, 
were implemented. A DC-coupled biasing electrode and an AC-coupled charge collection electrode (both with 1.5-$\mu\textrm{m}$ thick aluminum) 
outside and over the gain layer, respectively, were set on the front surface in Figure~\ref{2D_LGAD}. 
The biasing electrode was connected to the epi-layer 
through a uniform 100-nm-thick SiO$_2$ layer, while the charge collection electrode was insulated by the oxide. High potential of the reverse bias voltage was supplied from the backplane with 1.5- and 20-$\mu\textrm{m}$-thick uniform aluminum-contact and low-resistivity $p^{++}$-substrate, respectively. 
%
%

The doping profiles at the gain layer 
are shown in Figure~\ref{gainL30}. 
Also shown is the Secondary Ion Mass Spectrometry (SIMS) measured doping profile\footnote{Typical dynamic range of SIMS is 3--4 decades.} of an 
AC-LGAD's $n$-resistive layer\footnote{Private communications with scientists of Brookhaven National Laboratory.}, 
which was reproduced by Sentaurus TCAD process simulation. To compare the models also against the measured temperature effects on $V_\textrm{bd}$ of an LGAD, gain layer profiles displayed in Figure~\ref{gainL50} were implemented. 
The final doping profiles 
were reached by tuning the peak doping ($N_\textrm{p}$) and depth of the analytical $p^+$-layer and the epitaxial layer doping ($N_\textrm{epi}$) to reproduce
the measured 
$IV$-characteristics and $V_\textrm{bd}$ at 20~$^{\circ}$C. 
It should be noted that the tuned $p^+$-layer doping profiles 
are not intended to provide a detailed representation of the $p^+$-layer profiles in real AC-LGADs or LGADs, and the applied gain layer doping profiles should be 
regarded as effective. 

The modeled AC-LGAD and LGAD samples were designed and fabricated at Brookhaven National Laboratory (BNL) \cite{Giacomini2019,Giacomini2019b}. The experimental setups utilized for the electrical and charge collection characterizations at 
BNL and Texas Tech University (TTU) 
are described in \cite{Farook2026} and \cite{Peltola2020}, respectively.

\section{Simulation results} 
\label{simulations}
\subsection{Impact ionization models at room temperature} 
\label{Results_295K}
\begin{figure}[htb!]
\centering
\includegraphics[width=.80\textwidth]{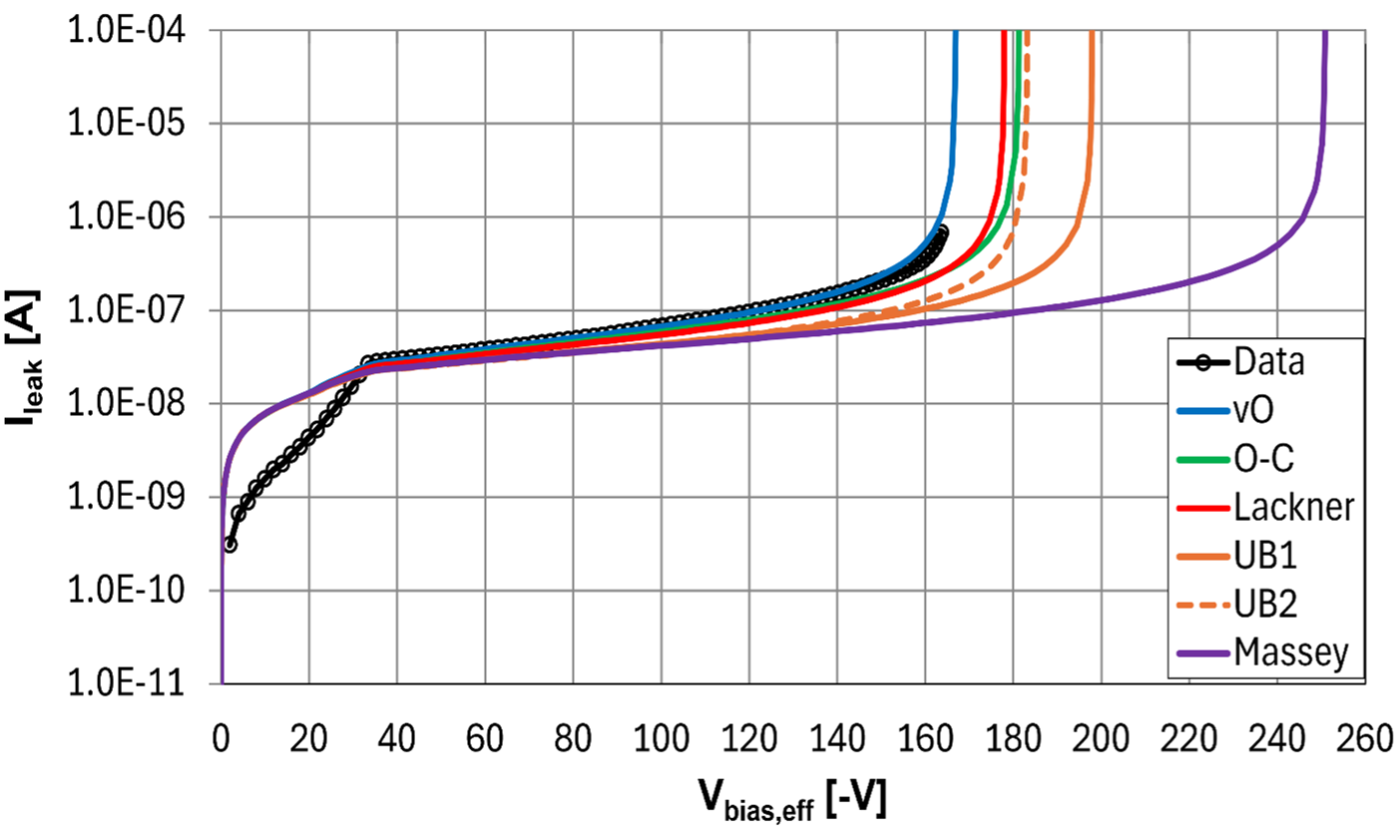}
\caption{\small Measured and simulated $I_\textrm{leak}$ and $V_\textrm{bd}$ as a function of effective $V_\textrm{bias}$ ($V_\textrm{bias,eff}$) for a 30-$\upmu\textrm{m}$ epi-thickness AC-LGAD at $T=295~\textrm{K}$. 
For the comparison of the impact ionization models, the parameters of the simulated $p^+$ and epi-layers were tuned and fixed with the vO-model (blue curve).
}
\label{Vbd_NpFixed}
\end{figure}

Figure~\ref{Vbd_NpFixed} presents the leakage current ($I_\textrm{leak}$) characteristics as a function of reverse bias voltage ($V_\textrm{bias}$) and $V_\textrm{bd}$ between the impact ionization models with fixed gain-layer properties from Figure~\ref{gainL30}, tuned with van Overstraeten-model to reproduce the $IV$-measurement of an AC-LGAD with 30-$\upmu\textrm{m}$ epitaxial thickness.  
The distinct slope change in both measured and simulated $IV$-curves at 33.4 V 
reflects the full depletion voltage ($V_\textrm{fd}$), where the active thickness of the device has become fully depleted of free charge carriers when the electric field has extended from $pn$-junction to the backplane of the AC-LGAD's epitaxial layer. 
The simulated leakage current at $V_\textrm{fd}<V_\textrm{bias}<V_\textrm{bd}$ and the breakdown voltage obtained with the van Overstraeten model agree closely with the measurements,
while the disagreement at $V_\textrm{bias}<V_\textrm{fd}$ for all models was found to be related to charge carrier lifetimes ($\tau_\textrm{e,h}$), which were kept constant between the models. 
%
%
%
%

The values of $V_\textrm{bd}$ extracted from the vertical part of the modeled $IV$-curves are displayed in Table~\ref{table_Vbd_RT}. All impact ionization models have distinct $V_\textrm{bd}$, with largest ${\Delta}V_\textrm{bd}=84~\textrm{V}$ between van Overstraeten and Massey models, i.e. for fixed gain layer properties 
Massey model requires about 50\% higher 
$V_\textrm{bias}$ 
for the avalanche onset than van Overstraeten.
\begin{table*}[htb!]
\centering
\caption{Extracted values of $V_\textrm{bd}$ from Figure~\ref{Vbd_NpFixed}. The uncertainty is from the non-vertical component of $I_\textrm{leak}$ above $V_\textrm{bd}$.  
}
\label{table_Vbd_RT}
\begin{tabular}{|c|c|}
\hline
{\bf {\small Model}} & {\bf {\small $V_\textrm{bd}$ at 295 K}} {\small [V]}\\ 
\hline
{\small van Overstraeten (vO)} & {\small $166\pm1$}\\%
\hline
{\small Okuto-Crowell (O-C)} & {\small $181\pm1$}\\%
\hline
{\small Lackner} & {\small $177\pm1$}\\%
\hline
{\small Bologna (UB1)} & {\small $197\pm1$}\\%
\hline
{\small New Bologna (UB2)} & {\small $183\pm1$}\\%
\hline
{\small Massey} & {\small $250\pm1$}\\%
\hline
\end{tabular}
\end{table*}
%

\begin{figure}[htb!]
    \centering
    \subfloat[]{\includegraphics[width=.48\linewidth]{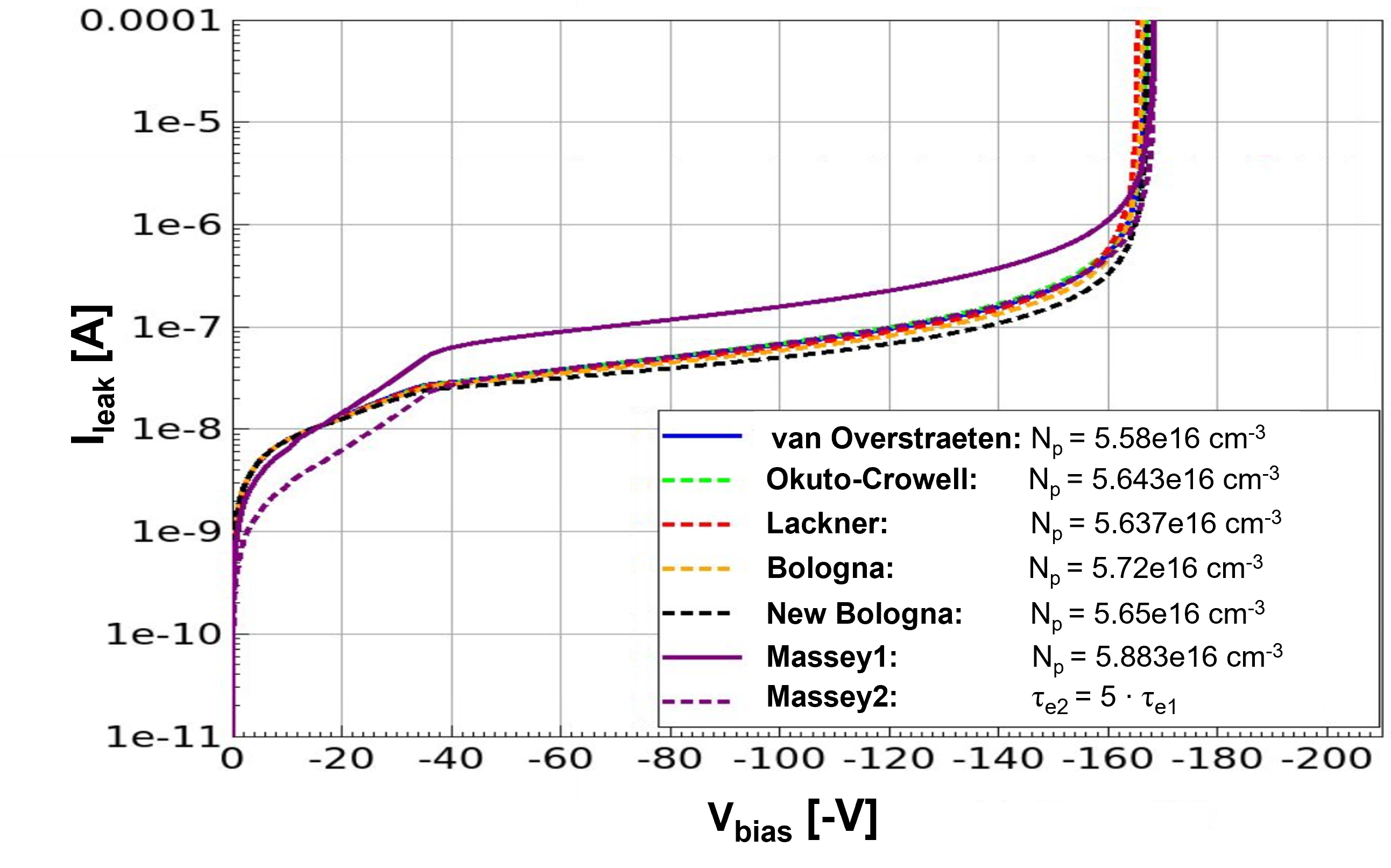}\label{VbdFixed}}\hspace{1mm}%
    \subfloat[]{\includegraphics[width=.5\linewidth]{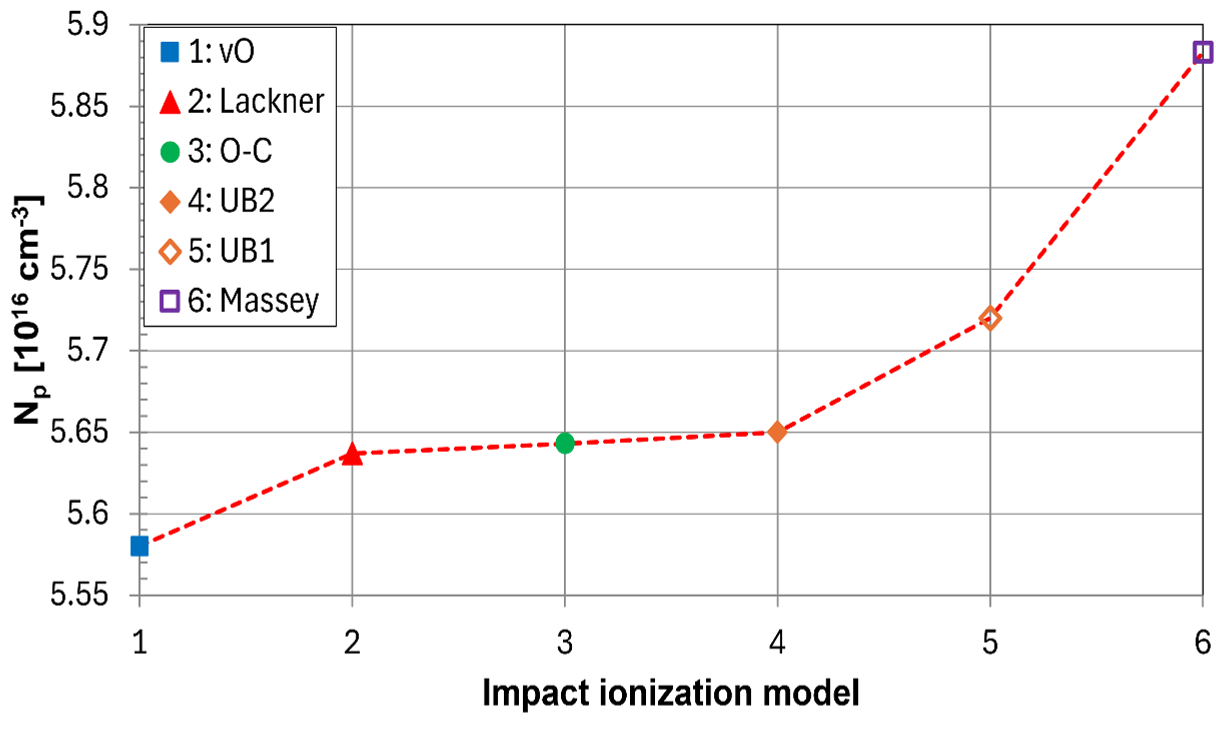}\label{NpIIM}}\\
    \subfloat[]{\includegraphics[width=.5\linewidth]{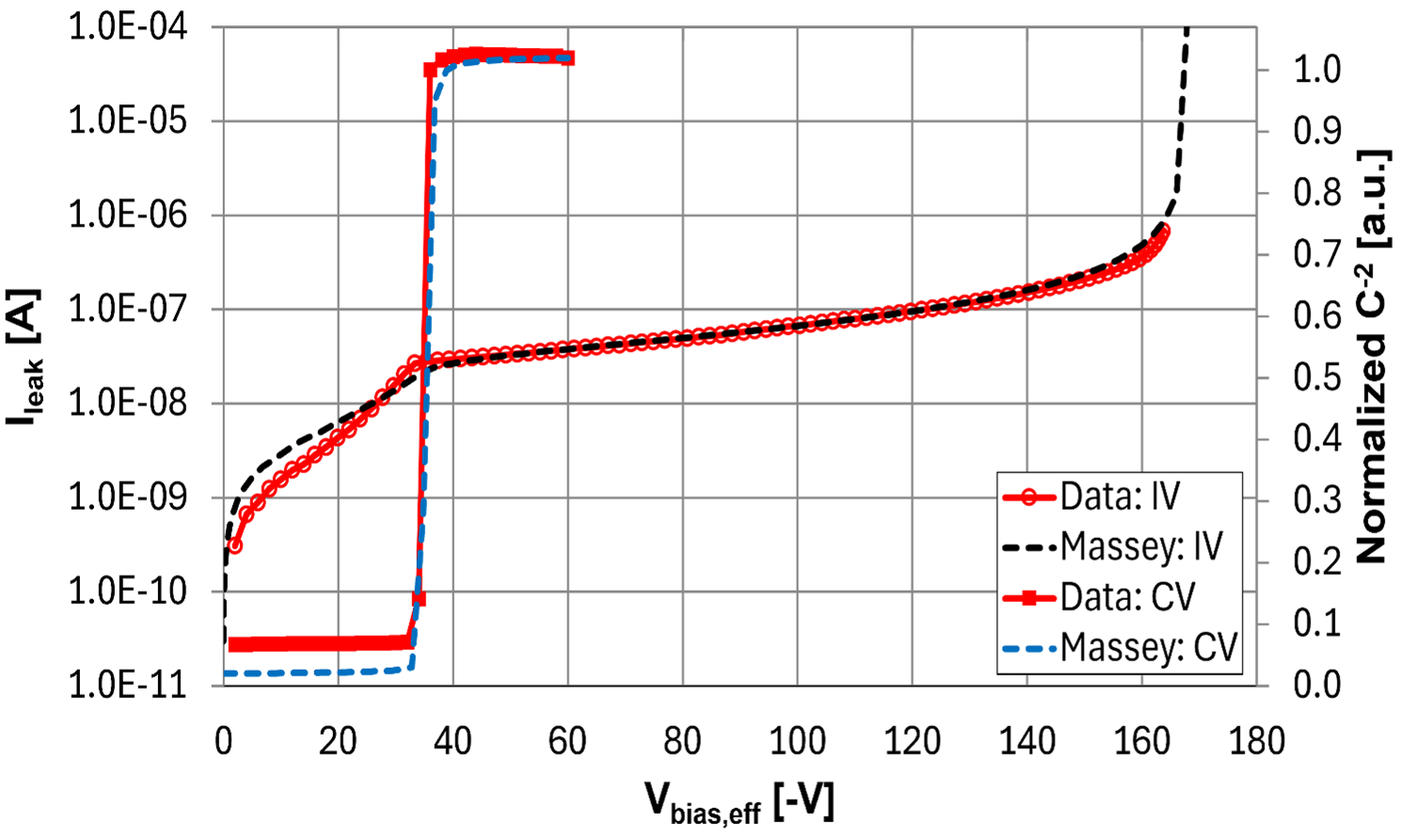}\label{IVCV_MasData}}
    \caption{\small (a) Simulated evolution of $I_\textrm{leak}$ with $V_\textrm{bias}$ for the modeled AC-LGAD in Figure~\ref{Vbd_NpFixed} with tuned values of $N_\textrm{p}$ to reach fixed $V_\textrm{bd}$ between models at $T=295~\textrm{K}$. `Massey2' indicates $I_\textrm{leak}$ for Massey model with five times longer electron lifetimes ($\tau_\textrm{e}$) to `Massey1'. (b) Required levels of $N_\textrm{p}$ for models 2--6 to reach matching $V_\textrm{bd}$ in Figure~\ref{VbdFixed} with vO-model. (c) Measured and Massey-model simulated $CV/IV$-characteristics with parameters of the modeled AC-LGAD fine-tuned to $N_\textrm{p}=6.112\times10^{16}~\textrm{cm}^{-3}$, $N_\textrm{epi}=6\times10^{12}~\textrm{cm}^{-3}$ and $\tau_\textrm{e,h}=0.15~\textrm{ms}$. 
    }
\label{Vbd_NpVaried}
\end{figure}

To investigate the models at matching $V_\textrm{bd}$ in Figure~\ref{VbdFixed}, $N_\textrm{p}$ of the $p^+$ layer was tuned to the levels displayed in Figure~\ref{NpIIM}. Massey, Bologna and models 2--4 (Lackner, Okuto and New Bologna) in Figure~\ref{NpIIM} require $N_\textrm{p}$ increase of 5.4, 2.5 and 1.0--1.3\%, respectively, for fixed $V_\textrm{bd}$ with van Overstraeten-model and data. Thus, it is evident that $V_\textrm{bd}$ is considerably sensitive to the variations in $N_\textrm{p}$. The sole model that displays also $I_\textrm{leak}$ increase with higher $N_\textrm{p}$ at $V_\textrm{bias}>V_\textrm{fd}$ is Massey. This was tunable to similar $I_\textrm{leak}$ levels with other models by increasing $\tau_\textrm{e}$ 5-fold, from 30 $\upmu\textrm{s}$ to 0.15 ms. Notably, tuning of $\tau_\textrm{e}$ influences also $IV$-characteristics at $V_\textrm{bias}<V_\textrm{fd}$, resulting in closer agreement with experimental data at low voltages. This is displayed in Figure~\ref{IVCV_MasData} that also shows the relation of the evolution of $IV$- and capacitance-voltage ($CV$) characteristics 
in the vicinity of $V_\textrm{fd}$.
%
%
%

\begin{figure}[htb!]
    \centering
    \subfloat[]{\includegraphics[width=.49\linewidth]{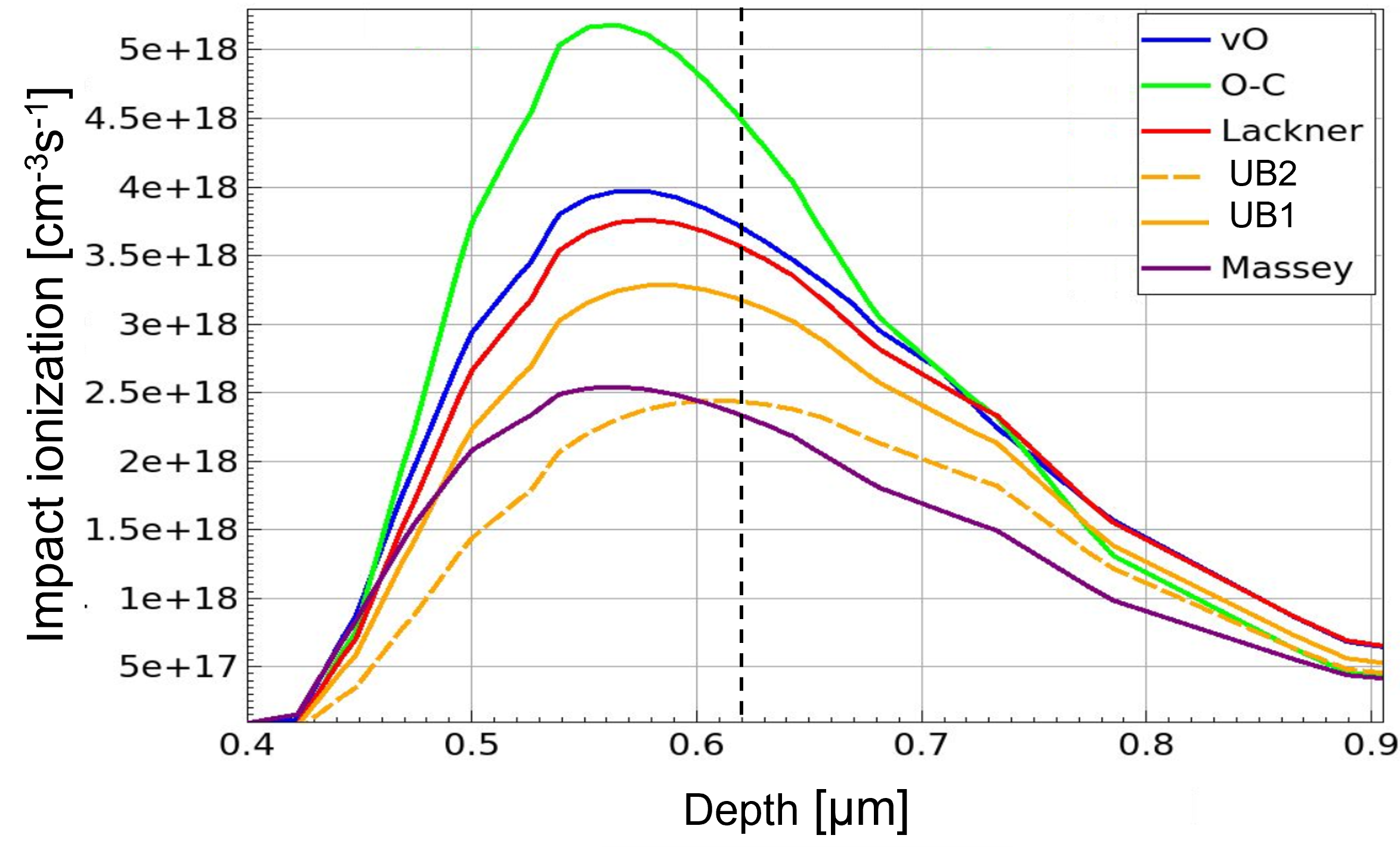}\label{IIM_1D}}\hspace{1mm}%
    \subfloat[]{\includegraphics[width=.49\linewidth]{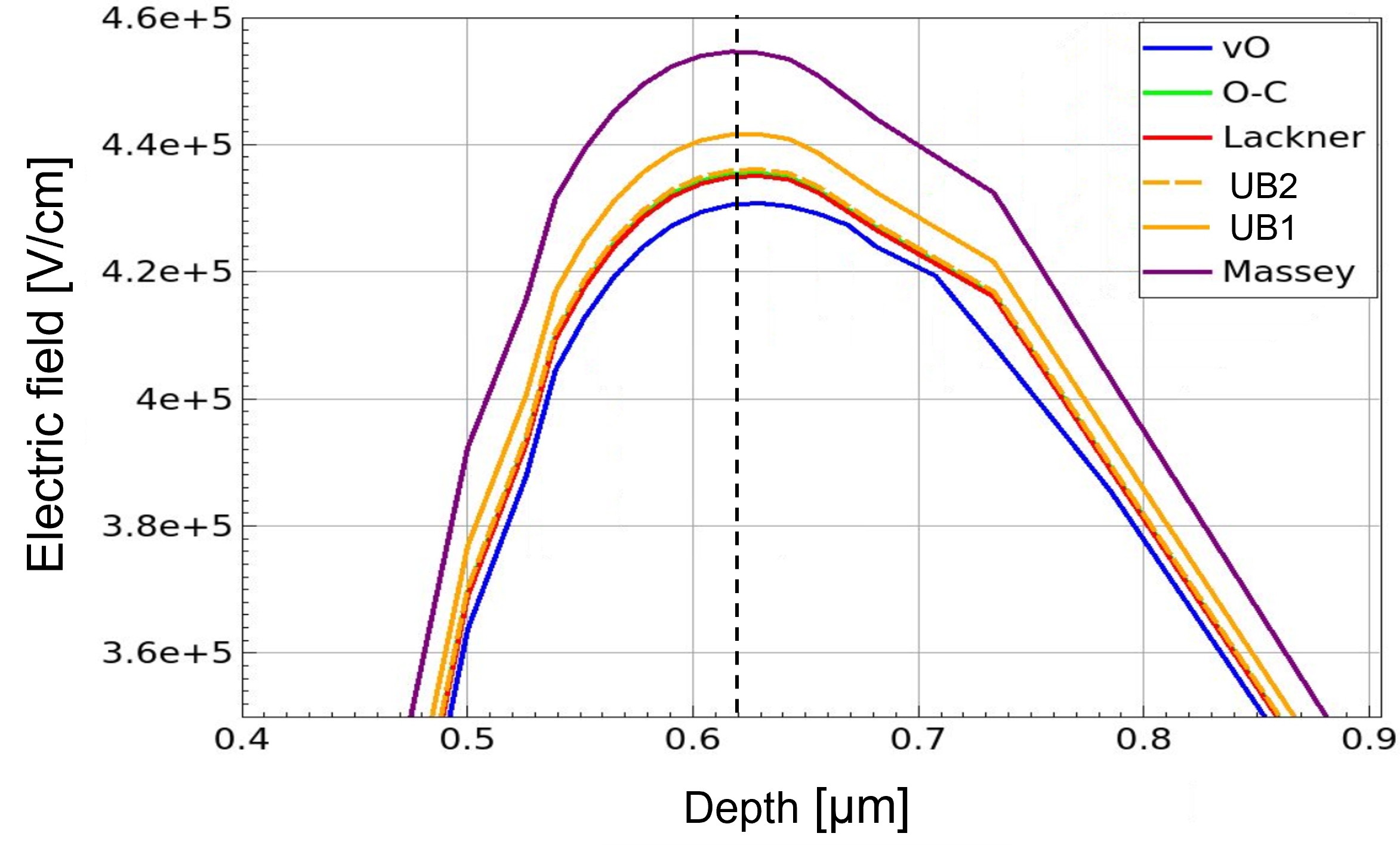}\label{Efield_1D}}
    \caption{\small Simulated depth distributions of (a) impact ionization and (b) electric field at the gain layer at 150 V and 295 K for the models with fixed $V_\textrm{bd}$ in Figure~\ref{Vbd_NpVaried}. Location of the $pn$-junction (black dashed line at $0.62~\upmu\textrm{m}$) 
    is indicated in the plots.
    }
\label{IIM_Efield}
\end{figure}

The next stage of the investigation with fixed $V_\textrm{bd}\approx166~\textrm{V}$ between the models was carried out at a constant $V_\textrm{bias}=150~\textrm{V}$, as an approximation of the optimal operating voltage ($V_\textrm{opt}$) for charge collection. Figure~\ref{IIM_1D} shows the depth distribution of impact ionization ($G_\textrm{aval}$ in Eq.~\ref{eq1}) in the proximity of the $pn$-junction 
with a cut made at the center of the gain layer in Figure~\ref{2D_LGAD}. Peak values of impact ionization do not display any dependence on $N_\textrm{p}$, with e.g. Massey and van Overstraeten models having highest and lowest $N_\textrm{p}$ in Figure~\ref{NpIIM}, respectively, while Okuto and New Bologna have highest and lowest maxima of impact ionization, respectively. It is also evident that the depth and width of the maxima are distinct between the models. Corresponding depth distributions of electric field 
in Figure~\ref{Efield_1D} show higher peak electric field ($E_\textrm{max}$) for higher $N_\textrm{p}$, as expected for the higher potential difference between $n$- and $p$-doped regions of the gain layer. Unlike impact-ionization maxima, 
the depth of $E_\textrm{max}$ is at the $pn$-junction for all models. This indicates that the depth of impact-ionization maxima is governed by $\mathrm{d}E/\mathrm{d}(\textrm{depth})$ rather than the absolute value of the electric field.
%
%

\begin{figure}[htb!]
    \centering
    \subfloat[van Overstraeten.]{\includegraphics[width=.33\linewidth]{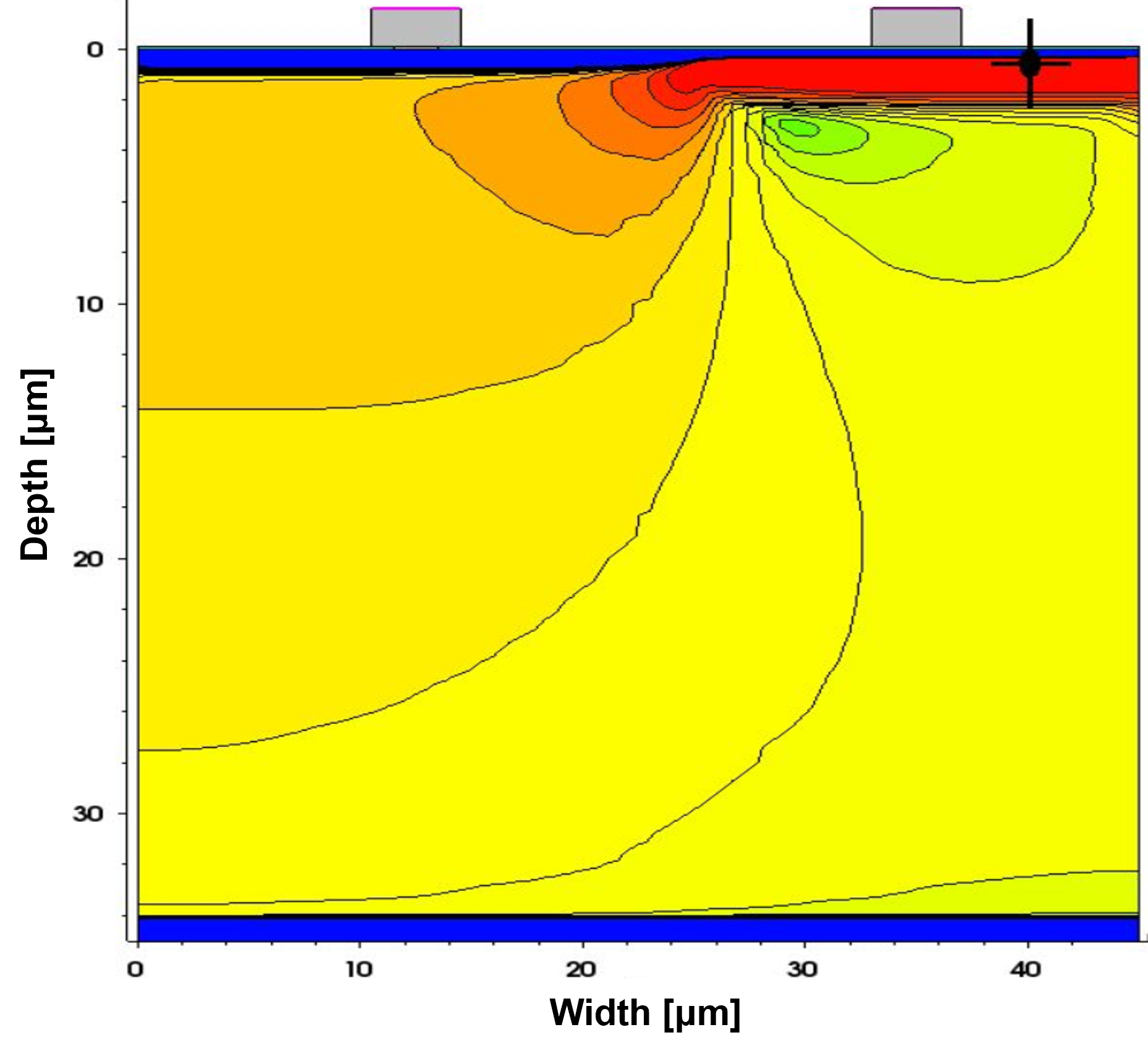}\label{2D_II_vO}}
    \subfloat[Okuto-Crowell.]{\includegraphics[width=.33\linewidth]{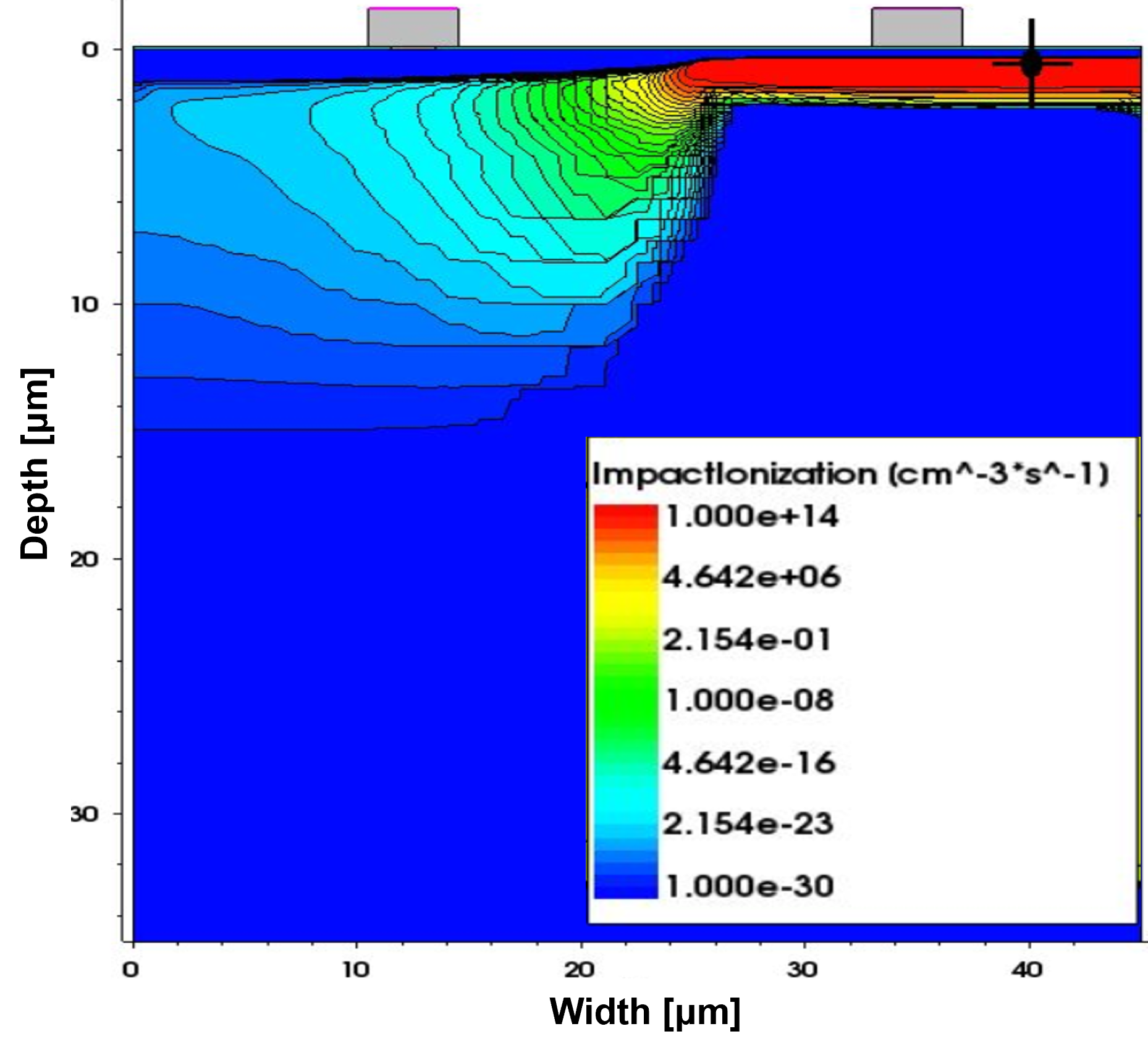}\label{2D_II_OC}}
    \subfloat[Lackner.]{\includegraphics[width=.33\linewidth]{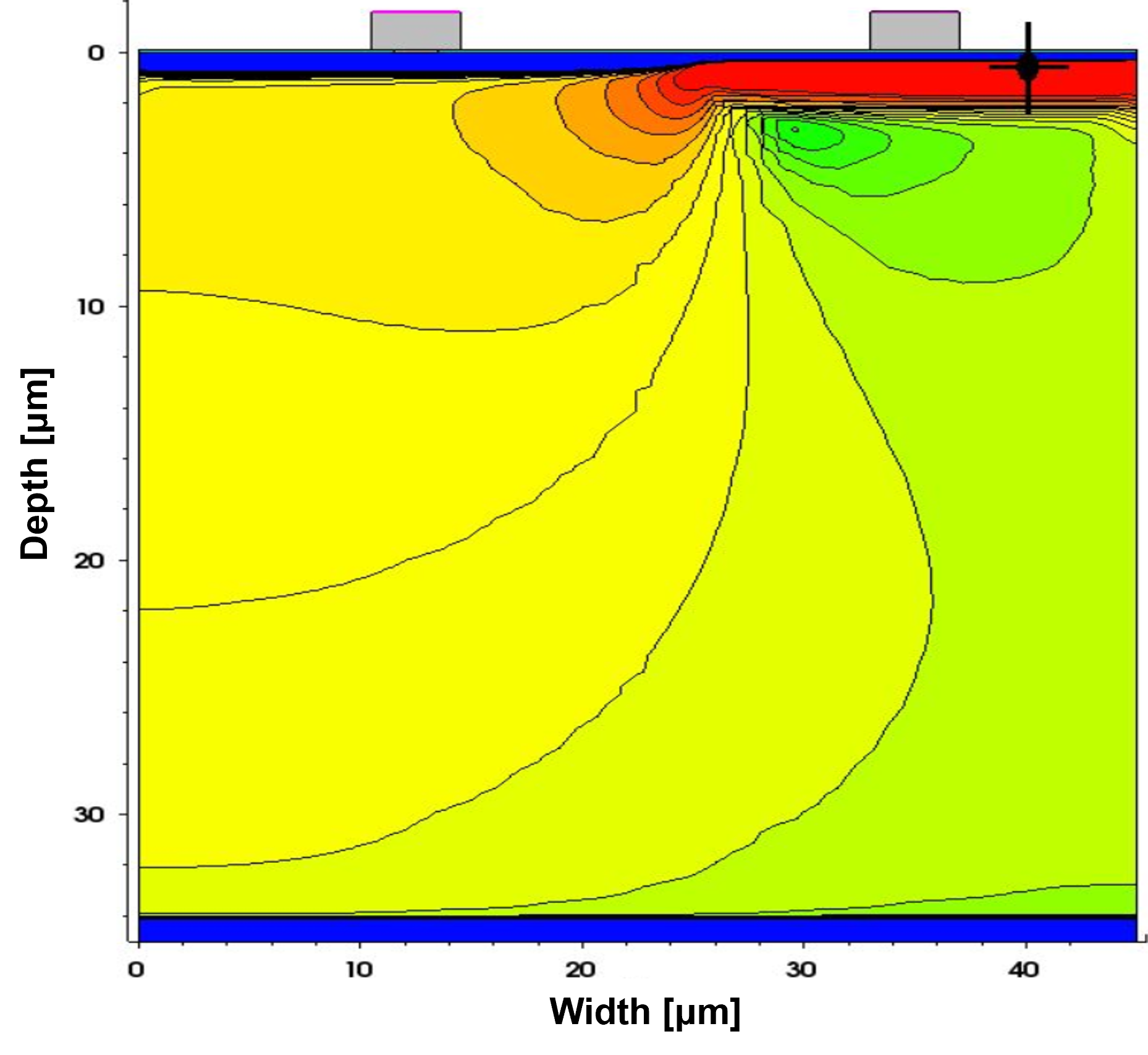}\label{2D_II_Lac}}\\
    \subfloat[Bologna.]{\includegraphics[width=.33\linewidth]{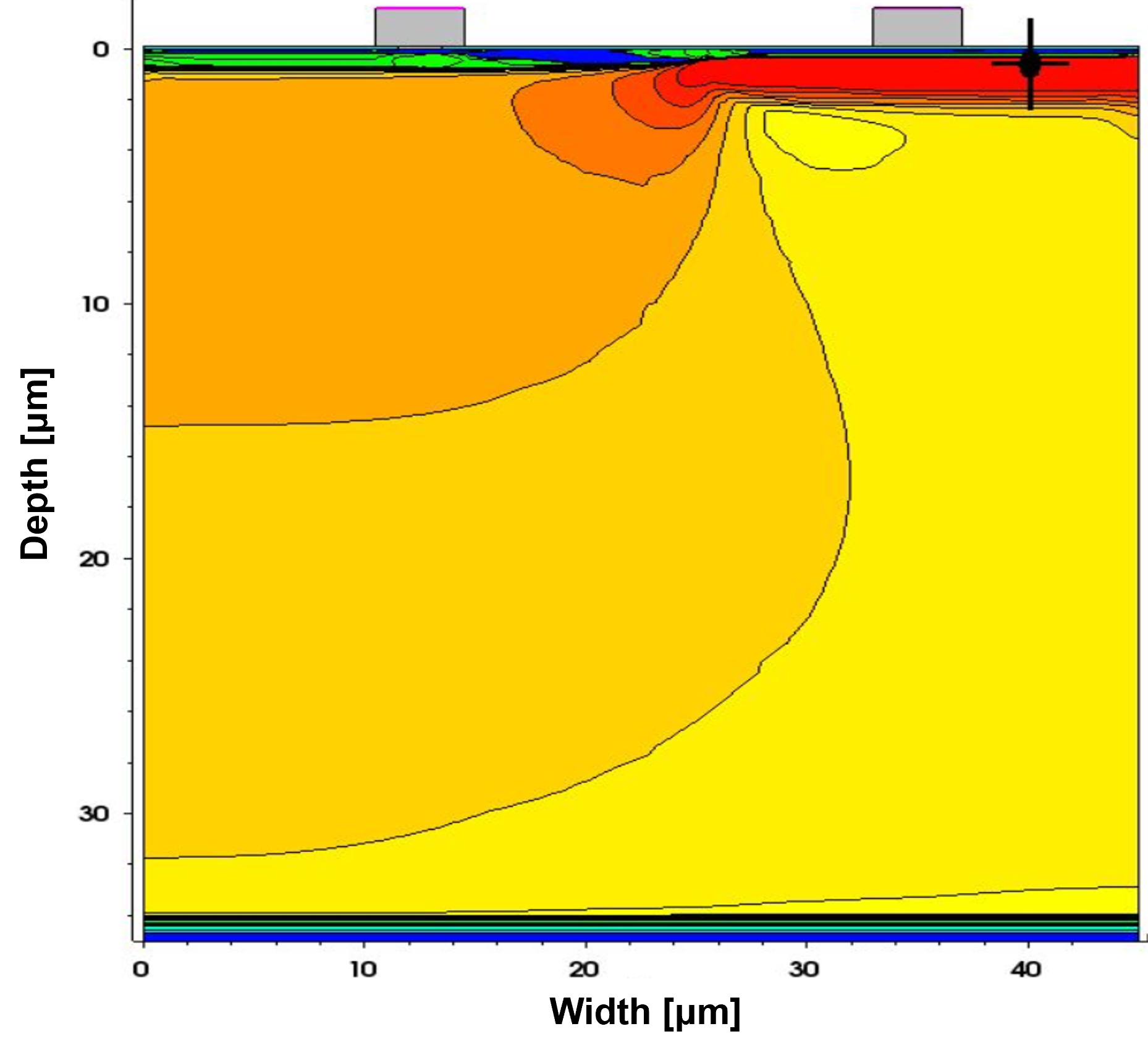}\label{2D_II_UB1}}
    \subfloat[New Bologna.]{\includegraphics[width=.33\linewidth]{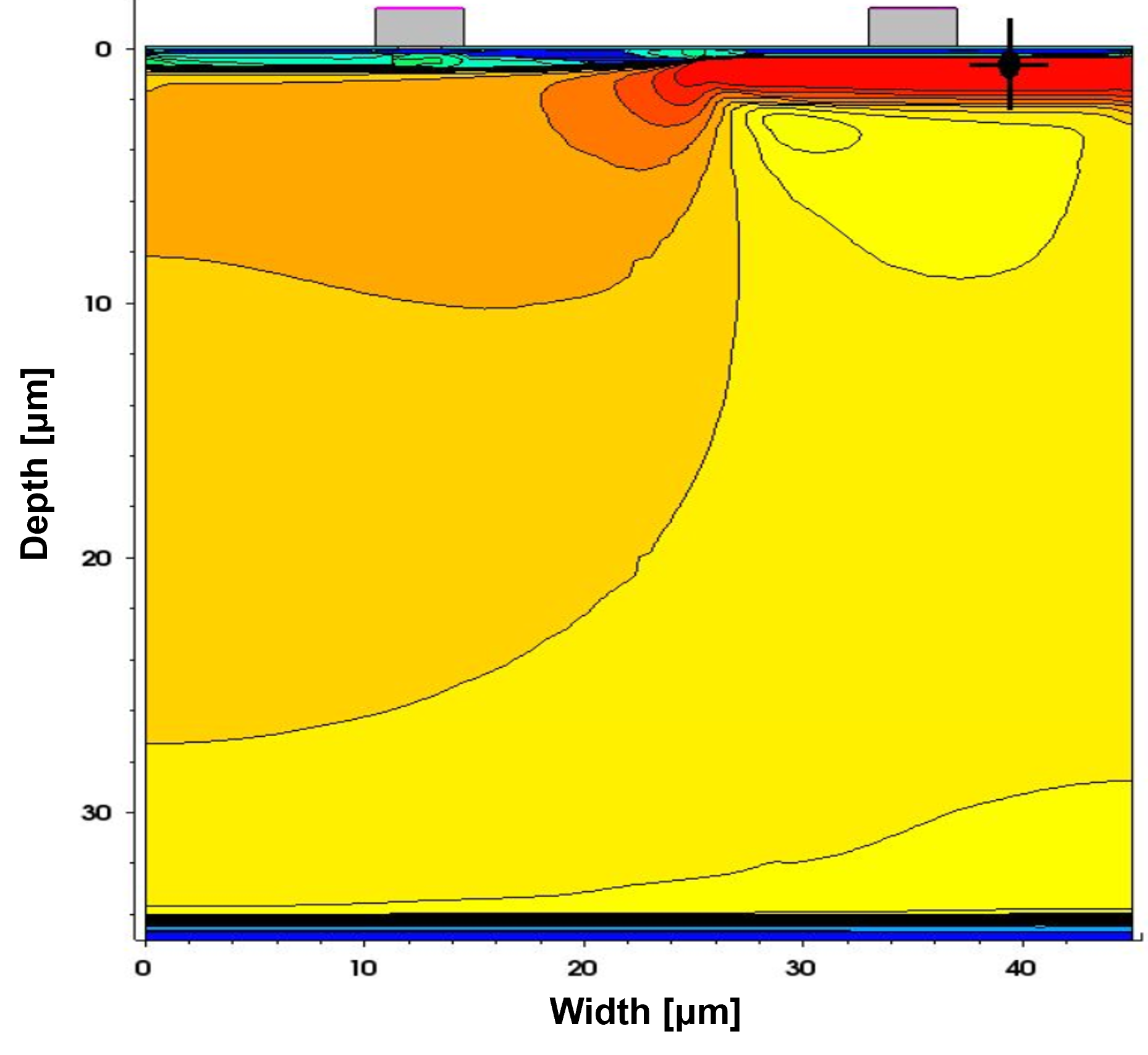}\label{2D_II_UB2}}
    \subfloat[Massey.]{\includegraphics[width=.33\linewidth]{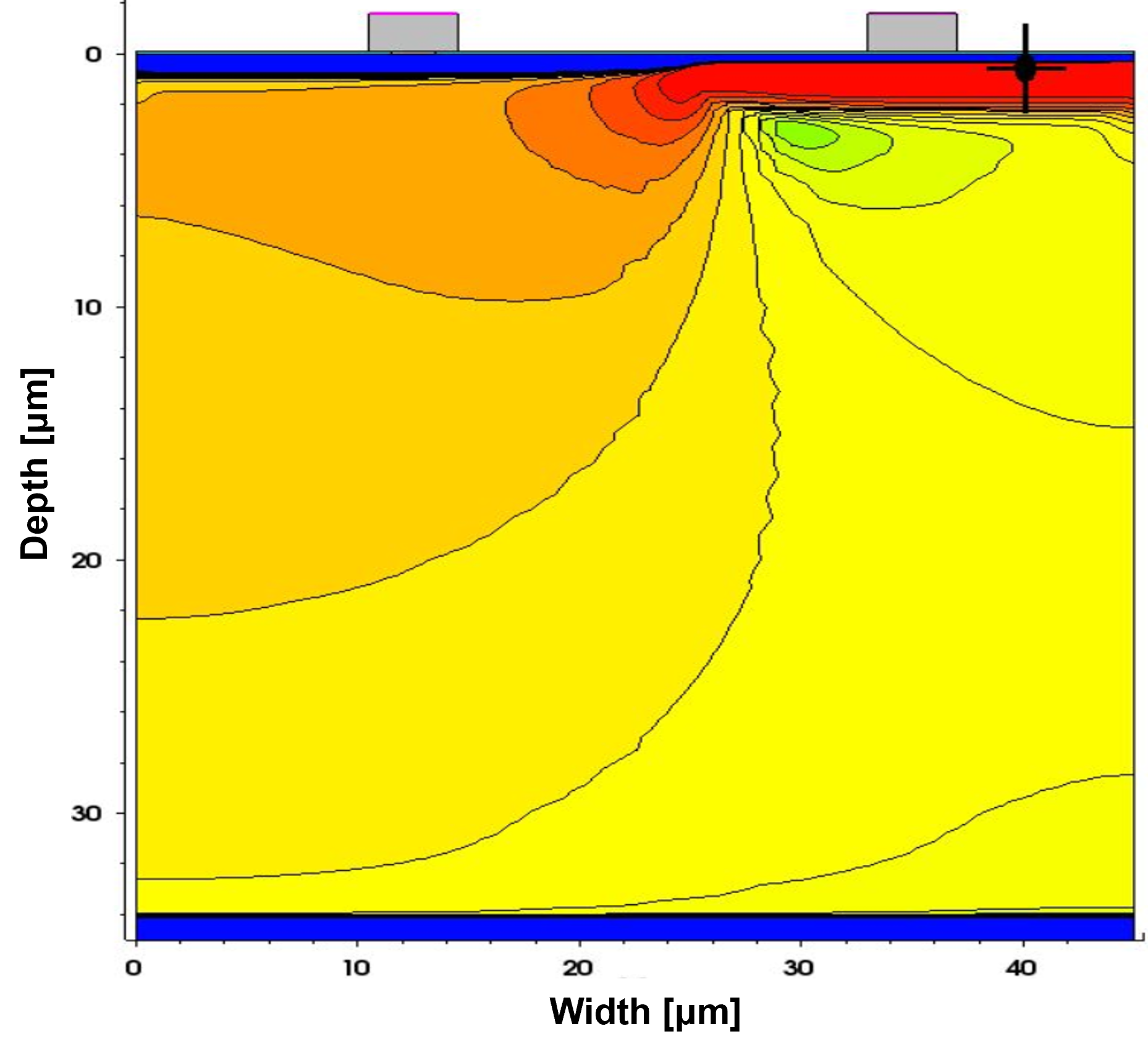}\label{2D_II_Mas}}
    \caption{\small The corresponding two-dimensional distributions of impact ionization to Figure~\ref{IIM_Efield} at the gain and 30-$\upmu\textrm{m}$-thick epitaxial layers for all six models. 
    The left and right electrodes at $\textrm{Depth}=0$ are the DC-coupled biasing and the AC-coupled charge collection contacts, respectively. The location of peak impact ionization is indicated by a black cross in each figure.
    }
\label{2D_IIM}
\end{figure}

Distributions of impact ionization throughout the gain and epitaxial layers of the modeled 2D AC-LGAD at $V_\textrm{opt}=150~\textrm{V}$ are presented in Figure~\ref{2D_IIM}. 
The lateral positions of impact ionization maxima are identical between the models, while the distributions of impact ionization in the 30-$\upmu\textrm{m}$-thick epi-layer are significantly varied. For Okuto and Lackner models the impact ionization is highly localized at the gain layer, e.g. at 20-$\upmu\textrm{m}$ depth below the charge-collection contact its values for the two models are 0 and $7~\textrm{cm}^{-3}\textrm{s}^{-1}$, respectively. At the same location the corresponding values for van Overstraeten, Bologna, New Bologna and Massey are $3.0\times10^{3}$, $3.0\times10^{6}$, $6.0\times10^{5}$ and $2.5\times10^{4}~\textrm{cm}^{-3}\textrm{s}^{-1}$, respectively.
%
%
\begin{figure}[htb!]
    \centering
    \subfloat[]{\includegraphics[width=.49\linewidth]{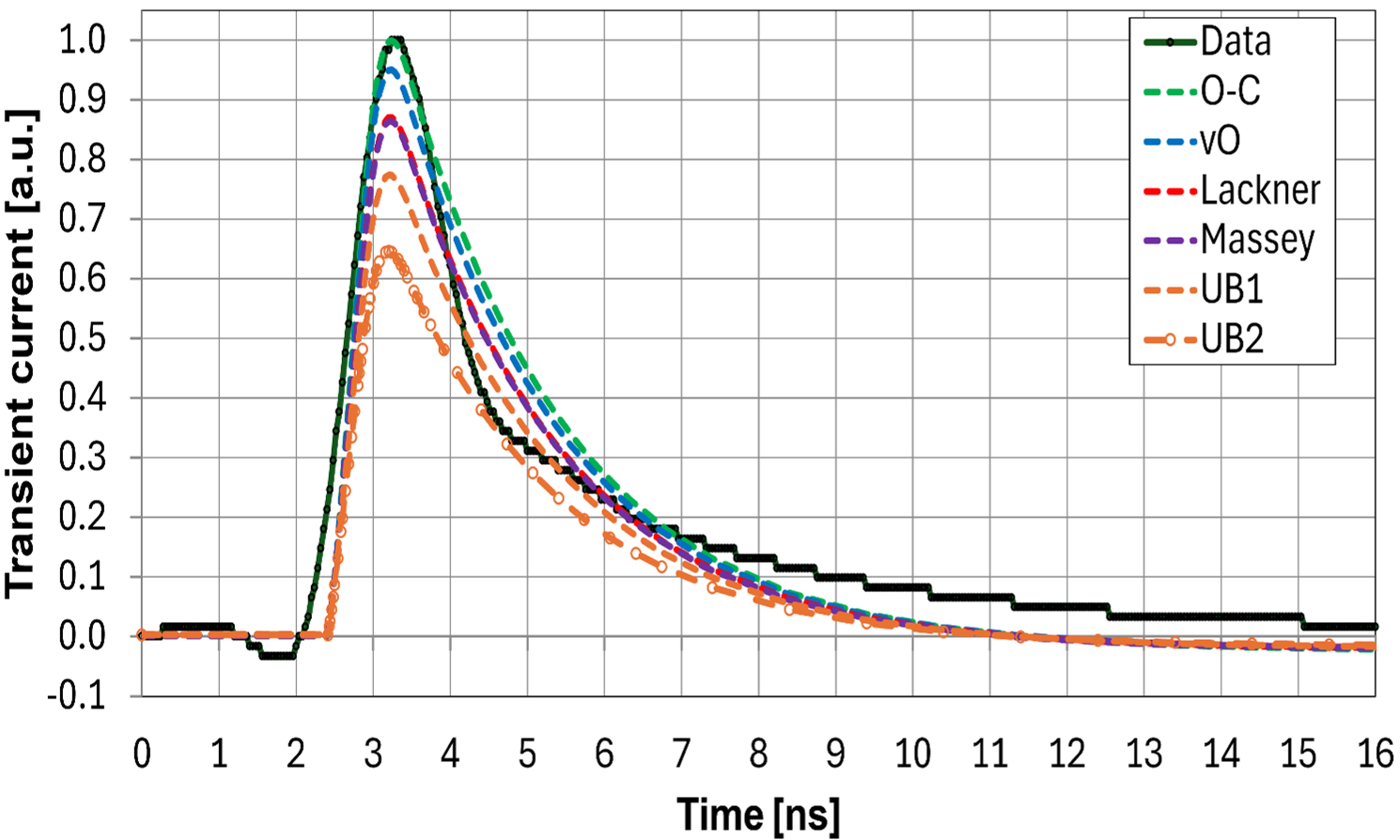}\label{TCT}}\hspace{1mm}%
    \subfloat[]{\includegraphics[width=.49\linewidth]{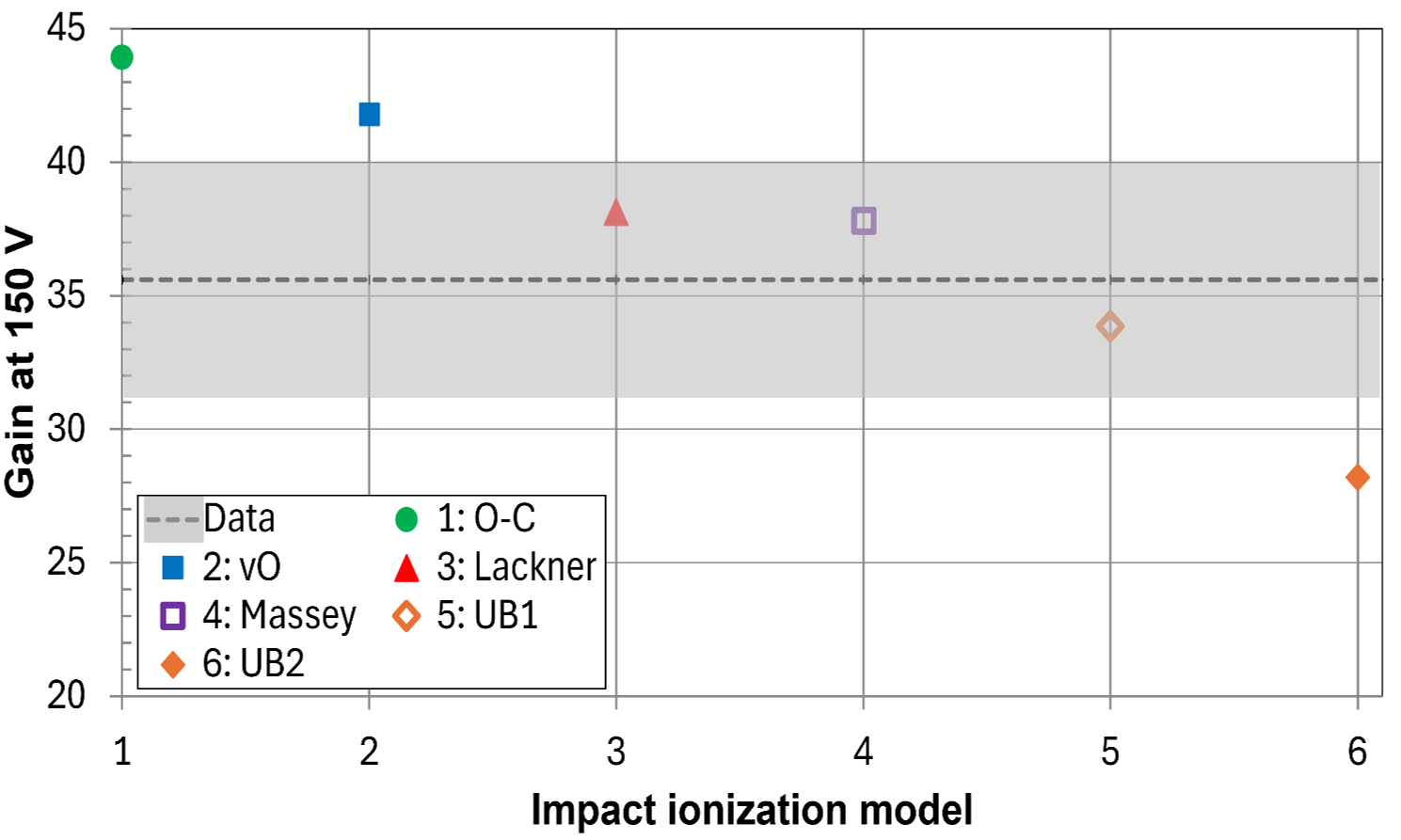}\label{Gain}}
    \caption{\small Measured and simulated (a) peak-normalized transient signals  and (b) gain from 16-MIP equivalent IR-laser illumination for the 30-$\upmu\textrm{m}$-thick AC-LGAD at 150 V and 295 K. The modeled gain layer properties correspond to the fixed $V_\textrm{bd}$ in Figure~\ref{Vbd_NpVaried} between the models and data, while the measured gain is $35.6\pm12.5\%$. 
    }
\label{TCT_gain}
\end{figure}
%

Figure~\ref{TCT} presents transient signals from infrared (IR) laser illumination for the impact ionization and electric field conditions 
in Figures~\ref{IIM_Efield} and~\ref{2D_IIM}. The measured transient signal was produced with the laser spot position at the center of a 400-$\upmu\textrm{m}$ wide inter-strip gap next to the charge collecting AC-strip. 
The IR-laser intensity was tuned to 16 minimum-ionizing particles (MIP) using a test diode without internal gain for stable transient-current signal in the AC-LGAD. Likewise, the simulated laser intensity was set equivalent to 16 MIPs to avoid any mismatch with the measurement from 
gain suppression, where sufficiently high space charge densities generated at the location of the charge injection can significantly reduce the strength of the electric field \cite{Curras2022}. The modeled laser position was set above the location of impact ionization maximum in Figure~\ref{2D_IIM}.

Qualitative investigation of peak-normalized transient signal shapes between models in Figure~\ref{TCT} shows that while the amplitudes differ substantially, 
rise- and decay times are identical. 
Corresponding comparison of pulse shapes between measurement and the highest amplitude simulated transient signal from Okuto model shows that the charge-carrier cloud is contained within the modeled sensor structure during their drift and displays sufficient agreement to extend the investigation to measured and simulated gain in Figure~\ref{Gain}. 

The modeled gain was determined as the ratio of the collected charges ($Q_\textrm{coll}$\footnote{$Q_\textrm{coll}$ is the time integral of transient current.}) in an AC-LGAD and identical device structure with $p^+$ layer removed (i.e., without internal gain) at 150 V. Measurement uncertainty of 12.5\% in Figure~\ref{Gain} was based on the fluctuations of laser intensity and thus, $Q_\textrm{coll}$ between the start and finish of the gain measurement with 
the test diode's reference $Q_\textrm{coll}$ 
measured before and after the AC-LGAD measurement. 

It is evident that the gains of Lackner, Massey and Bologna models in Figure~\ref{Gain} are consistent with 
the measurement within the uncertainties, while Okuto and van Overstraeten overestimate and New Bologna underestimates the gain. Variation of gain between models is significant with $\textrm{gain}_\textrm{min,UB2}=0.64\times\textrm{gain}_\textrm{max,O-C}$. As for the impact ionization maxima in Figure~\ref{IIM_1D}, gain values 
do not display any dependence on $N_\textrm{p}$, but rather a combined influence of impact ionization and electric field distributions in the vicinity of $pn$-junction. For example, while Massey model has lower impact ionization maximum than Lackner in Figure~\ref{IIM_1D}, its higher $E_\textrm{max}$ in Figure~\ref{Efield_1D} is sufficient to result in similar gains between 
the two models. Similarly, lowest peak impact ionization and low $E_\textrm{max}$ for New Bologna produce lowest gain of the models.
%
\subsection{Temperature evolution of breakdown voltages}
\label{Vbd_T}
\begin{figure}[htb!]
    \centering
    \subfloat[$20~\upmu\textrm{m}$.]{\includegraphics[width=.49\linewidth]{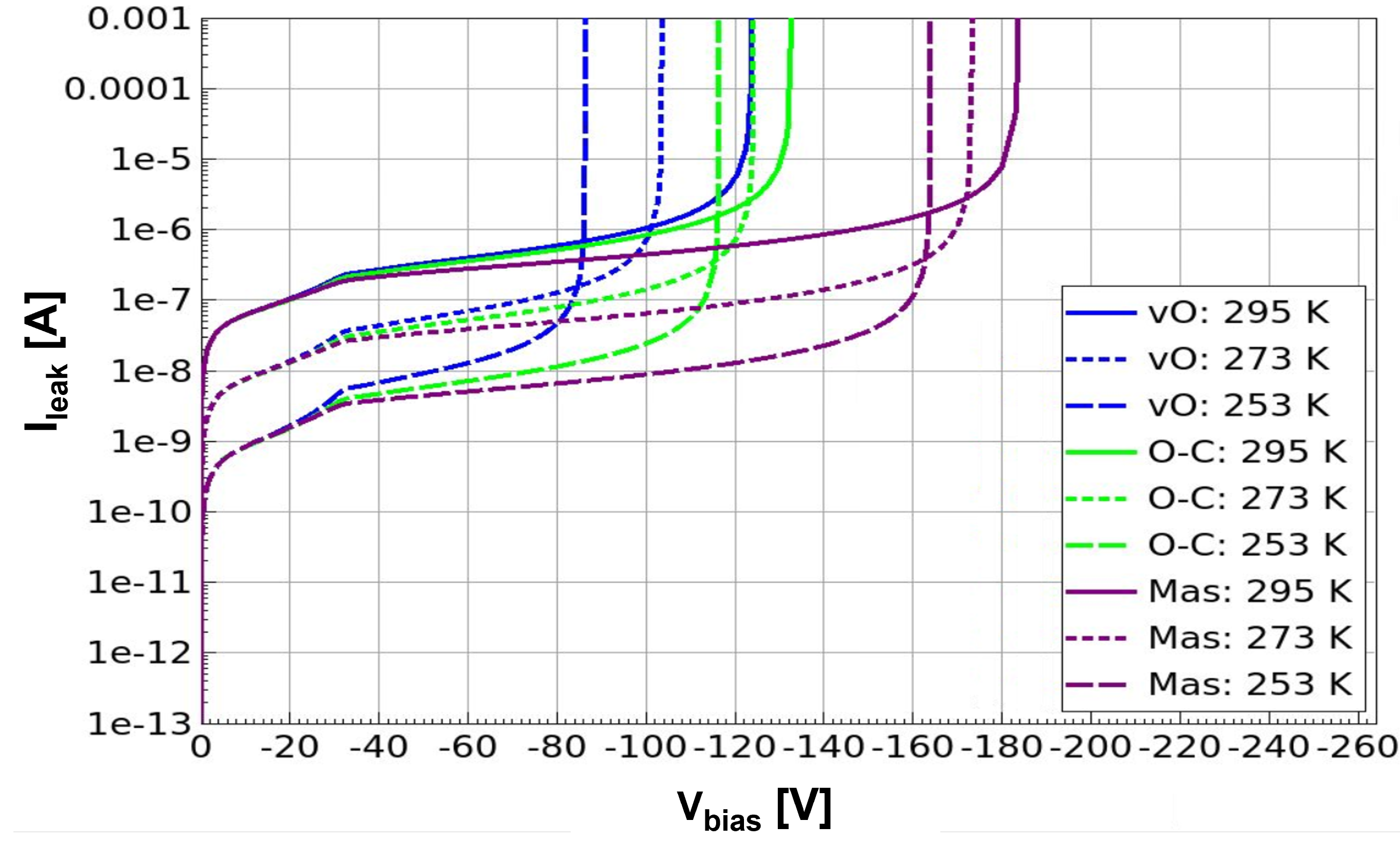}\label{TCAD_IV_20um}}\hspace{1mm}%
    \subfloat[$30~\upmu\textrm{m}$.]{\includegraphics[width=.49\linewidth]{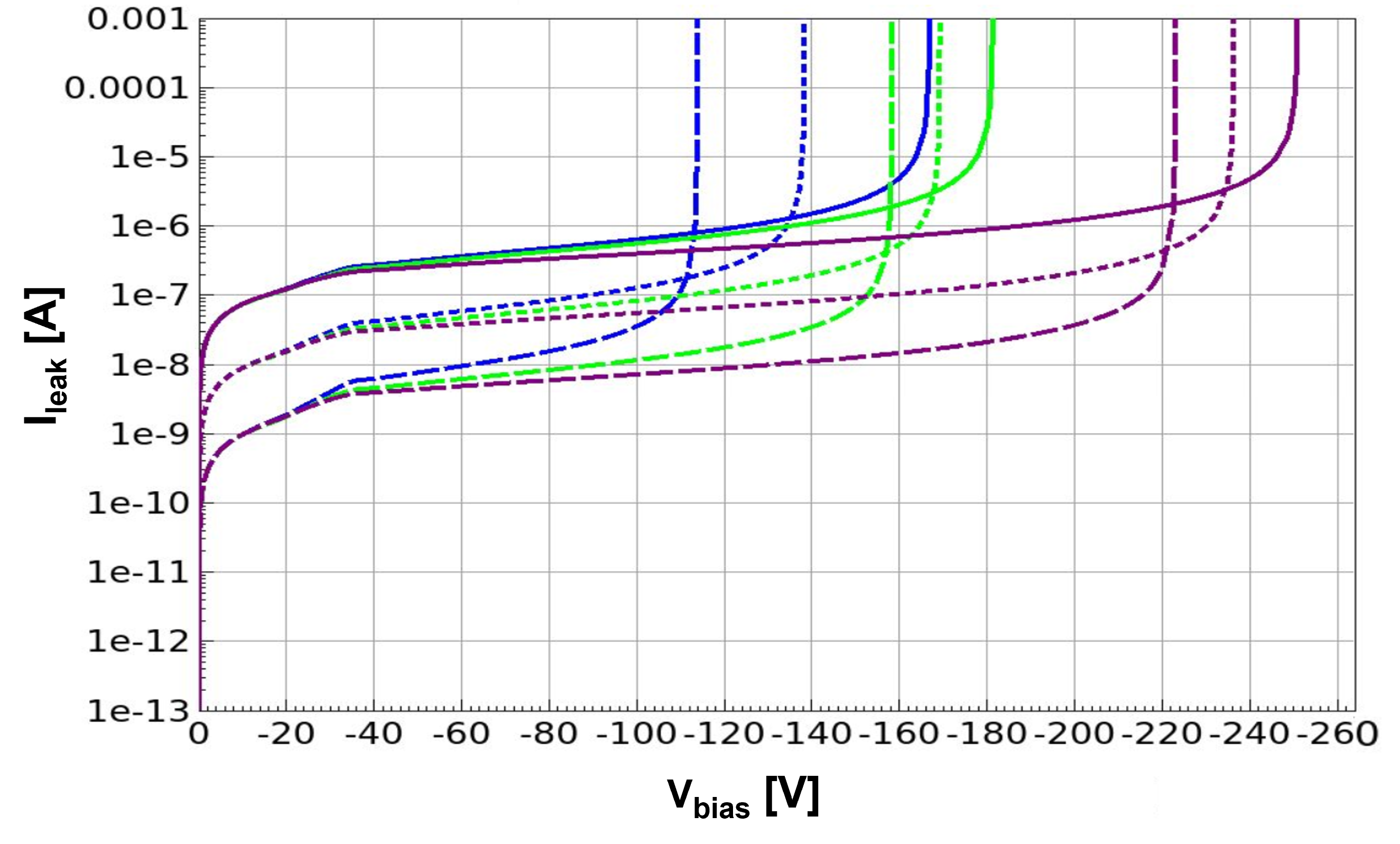}\label{TCAD_IV_30um}}\\
    \subfloat[$50~\upmu\textrm{m}$.]{\includegraphics[width=.49\linewidth]{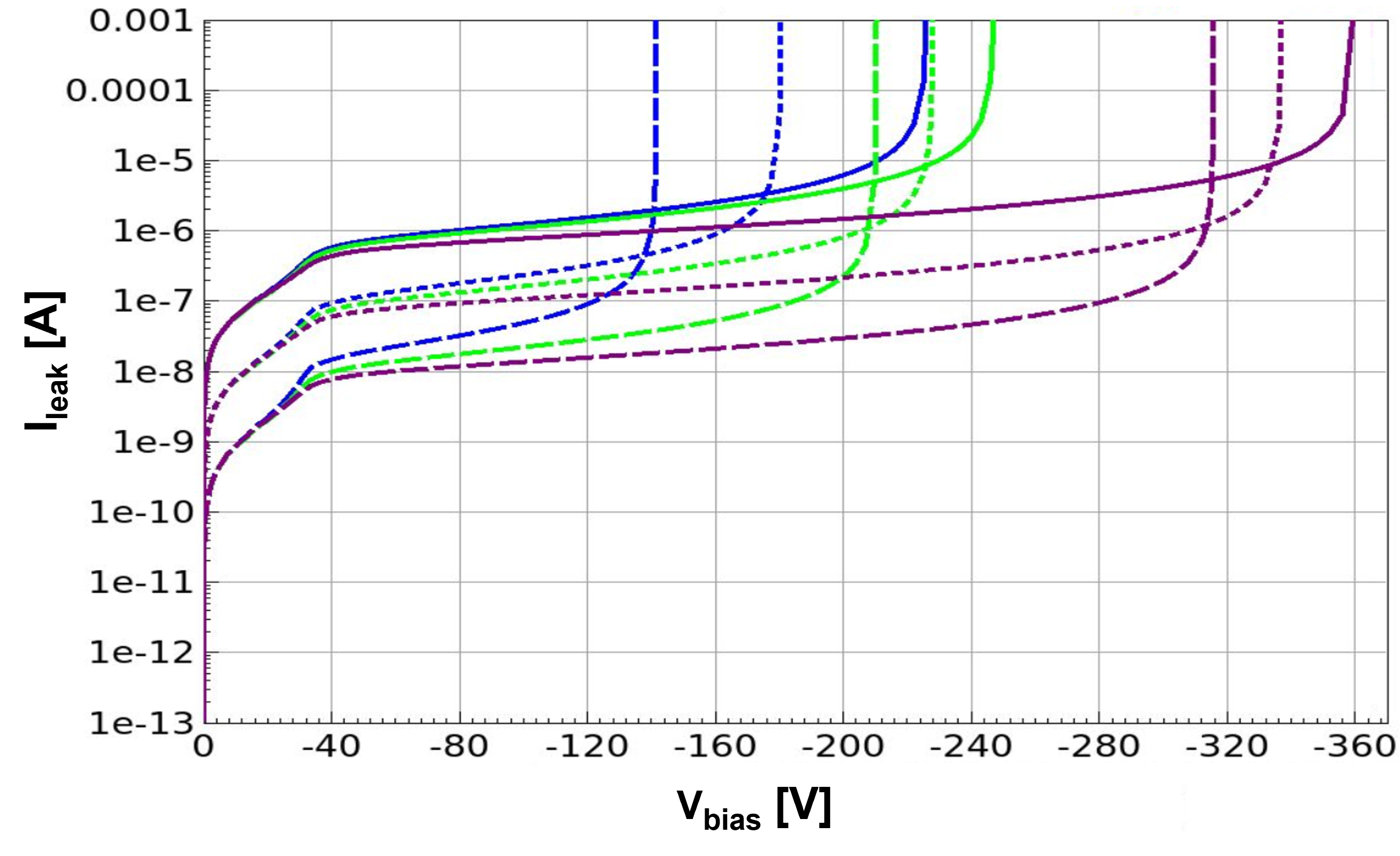}\label{TCAD_IV_50um}}
    \caption{\small Simulated AC-LGAD's $IV$-characteristics and evolution of $V_\textrm{bd}$ with temperature between 253 and 295 K for three epi-thicknesses. Device parameters $N_\textrm{p}$ and $N_\textrm{epi}$ are identical between the three models.
    }
\label{LGAD_TCAD_IV_T}
\end{figure}

For the investigation of temperature effects on $V_\textrm{bd}$ in AC-LGADs with varied epi-thicknesses ($t_\textrm{epi}$), $N_\textrm{p}$ 
and the other gain-layer properties were held constant, as in Figure~\ref{Vbd_NpFixed}. Additionally, for the clarity of presentation the simulation results for this section of the study focus on van Overstraeten, Okuto and Massey to represent models with lowest, intermediate and highest values of $V_\textrm{bd}$ in Figure~\ref{Vbd_NpFixed}. This selection also allows straightforward comparison with previous studies that applied same three models \cite{Ferrero2021,Rivera2023}. The investigated temperature range of 253--295 K in Figure~\ref{LGAD_TCAD_IV_T} was chosen to account for the 
expected operating temperatures of AC-LGADs in HEP-experiments.

Figures~\ref{TCAD_IV_20um},~\ref{TCAD_IV_30um} and~\ref{TCAD_IV_50um} 
show that the experimentally observed increase of leakage current at $V_\textrm{fd}<V_\textrm{bias}<V_\textrm{bd}$ and $V_\textrm{bd}$ with temperature, along with $T$-independent $V_\textrm{fd}$, 
were reproduced by the applied models for all three investigated $t_\textrm{epi}$. 
Agreement between the measured and simulated temperature 
evolution of these properties 
was reported in an accompanying study \cite{Farook2026}, where their trends are discussed in more detail. 
%
%
%

\begin{figure}[htb!]
    \centering
    \subfloat[]{\includegraphics[width=.49\linewidth]{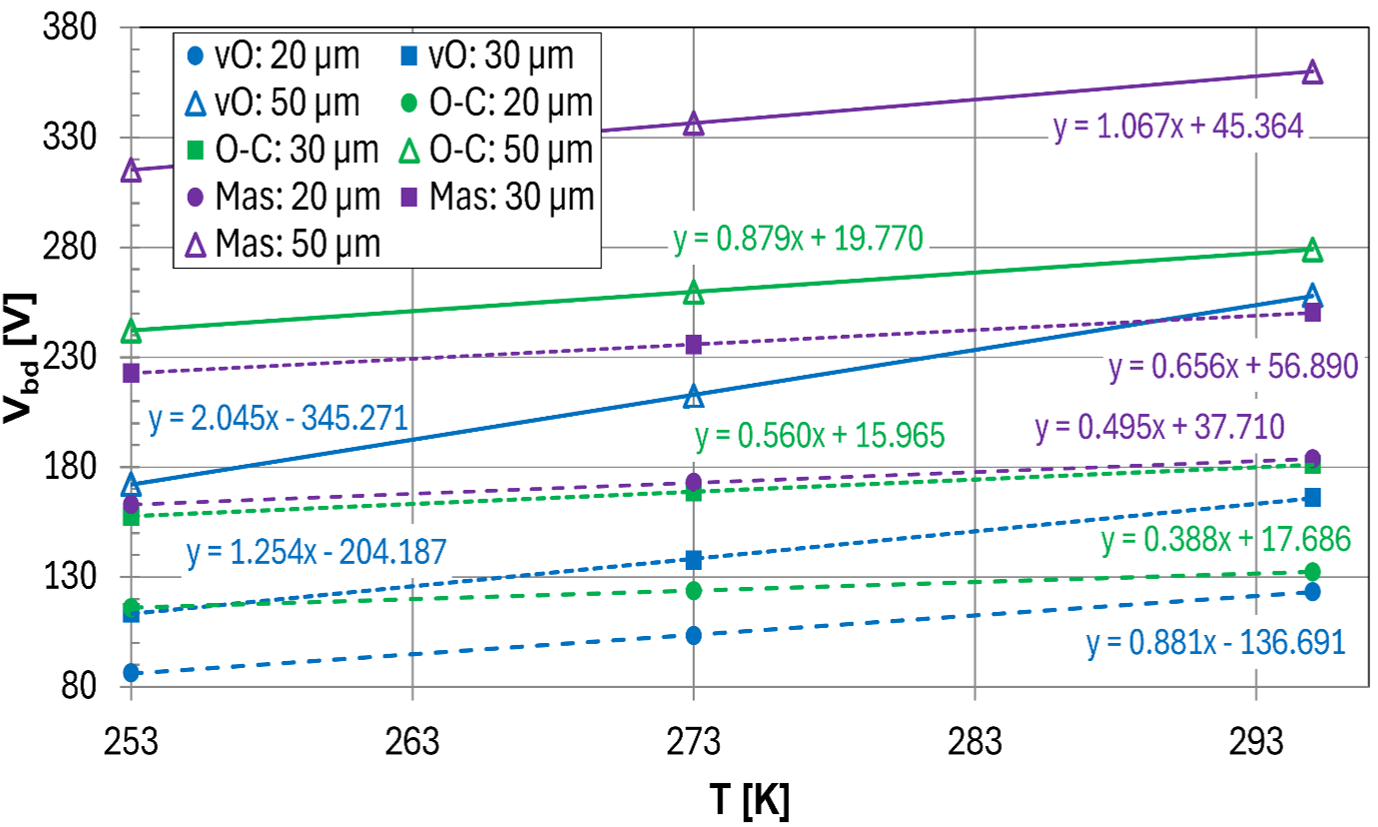}\label{slopes}}\hspace{1mm}%
    \subfloat[]{\includegraphics[width=.49\linewidth]{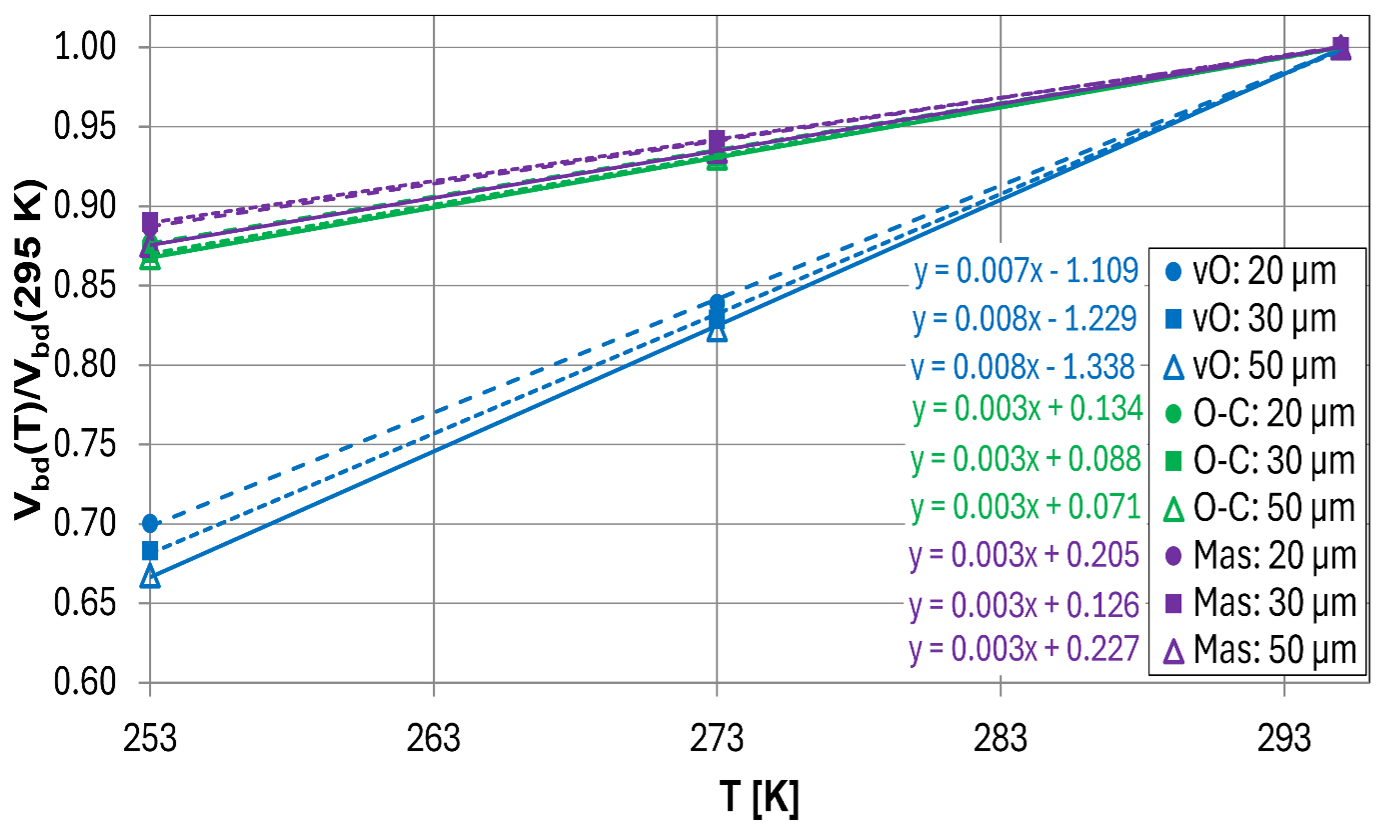}\label{ratios}}
    \caption{\small (a) Values of $V_\textrm{bd}$($T$) extracted from the $IV$-curves in Figure~\ref{LGAD_TCAD_IV_T} and (b) their ratios to $V_\textrm{bd}$ at 295 K for each epi-thickness and model. The parameters of the linear fits for each dataset are displayed in the plots.
    }
\label{LGAD_SlopeRatio}
\end{figure}

Figure~\ref{LGAD_TCAD_IV_T} displays also a clear dependence of 
$V_\textrm{bd}$ on the epi-thickness, with 
thinner AC-LGADs having lower breakdown voltages at 
equal $T$. 
The same can be observed from Figure~\ref{slopes}, where the extracted values of $V_\textrm{bd}$ are shown as a function of temperature. It is evident that the simulated $V_\textrm{bd}$ has linear dependence on temperature with steeper slopes ($m$) reflecting increasing $t_\textrm{epi}$ for all three models. 
%
This can be expected since thicker epi-layer 
will require higher $V_\textrm{bias}$ to reach the critical electric field for the avalanche onset. The change of temperature 
affects impact ionization coefficients (less scattering at lower $T$) and to compensate that 
higher $V_\textrm{bias}$ is needed at larger thicknesses.
The correlation between $V_\textrm{bd}$ and $t_\textrm{epi}$ is further displayed in Figure~\ref{ratios} where the relative increase of $V_\textrm{bd}$ with $T$ remains essentially constant for all $t_\textrm{epi}$, regardless of model. 
%
%

The significantly varied $T$-evolution of $V_\textrm{bd}$ between the models in Figure~\ref{slopes} is compared to the measured results in Table~\ref{BNL_Vbd_T}. 
The linear slopes 
extracted from 
$V_\textrm{bd}(T)$-data of three samples were produced at 
BNL as a part of the study presented in \cite{Farook2026}. Notably, the available data 
for 50-$\upmu\textrm{m}$ thickness is from LGADs, 
while the modeled device has AC-LGAD like gain layer in Figure~\ref{gainL30}. 
Table~\ref{BNL_Vbd_T} displays that for the two experimentally tested nominal values of $t_\textrm{epi}$, Okuto and Massey models are within uncertainty and close to measured $m$ for 20-$\upmu\textrm{m}$ thickness, respectively, while only Massey is 
providing close prediction of
the 50-$\upmu\textrm{m}$-thick LGAD data. For the data from both thicknesses, van Overstraeten overestimates $m$ substantially, while for 50-$\upmu\textrm{m}$ thickness data Okuto underestimates $m$ by about 20\%.
\begin{table*}[htb!]
\centering
\caption{AC-LGAD and LGADs of two nominal epi-thicknesses and their $V_\textrm{bd}(T)$-slopes 
($m$) measured at 
BNL, as well as corresponding simulated slopes from Figure~\ref{slopes}. Uncertainties are the standard errors of the least squares method applied for the calculation of the slopes.
}
\label{BNL_Vbd_T}
\begin{tabular}{|c|c|c|c|c|c|c|}
\hline
\multirow{2}{*}{{\bf {\small Sensor type}}} & \multirow{2}{*}{{\bf {\small Sensor ID}}} & \multirow{2}{*}{{\bf {\small Epi-thickness}}} & \multirow{2}{*}{{\bf {\small $m$[data]}}} & \multirow{2}{*}{{\bf {\small $m$[vO]}}} & \multirow{2}{*}{{\bf {\small $m$[O-C]}}} & \multirow{2}{*}{{\bf {\small $m$[Massey]}}}\\[0.9mm]%
{ } & { } & {\small [$\upmu\textrm{m}$]} & {\small [V/K]} & {\small [V/K]} & {\small [V/K]} & {\small [V/K]}\\
\hline
{\small AC-LGAD} & {\small W3081} & {\small 20} & {\small $0.41\pm0.01$} & {\small $0.88\pm0.01$} & {\small $0.39\pm0.01$} & {\small $0.50\pm0.01$}\\%
\hline
{\small LGAD} & {\small W3045} & {\small 50} & {\small $1.09\pm0.01$} & \multirow{2}{*}{\small $2.04\pm0.01$} & \multirow{2}{*}{\small $0.88\pm0.01$} & \multirow{2}{*}{\small $1.07\pm0.01$}\\%
\cline{1-4}
{\small LGAD} & {\small W3058} & {\small 50} & {\small $1.12\pm0.01$} & & &\\%
\hline
\end{tabular}
\end{table*}
%

To investigate the disagreements between experimental and simulated values of $m(V_\textrm{bd}(T))$ in Table~\ref{BNL_Vbd_T}, the three models were also considered with 
parameters optimized against measured gain at $T=258-313~\textrm{K}$, introduced in 
the Appendix of \cite{Rivera2023}. Figure~\ref{VbdT_t_epi} presents evolution of $m(V_\textrm{bd}(T))$ 
with $t_\textrm{epi}$ for the data and for the three models both with original and optimized parameters. Only van Overstraeten benefits from the optimized parameters (with 
$m$ reducing by 30\%), while Massey is the sole model in agreement with experimental results, displaying linear dependence on $t_\textrm{epi}$ with $m=0.0193~\textrm{V/(K}\upmu\textrm{m)}$. 
\begin{figure}[htb!]
\centering
\includegraphics[width=.8\textwidth]{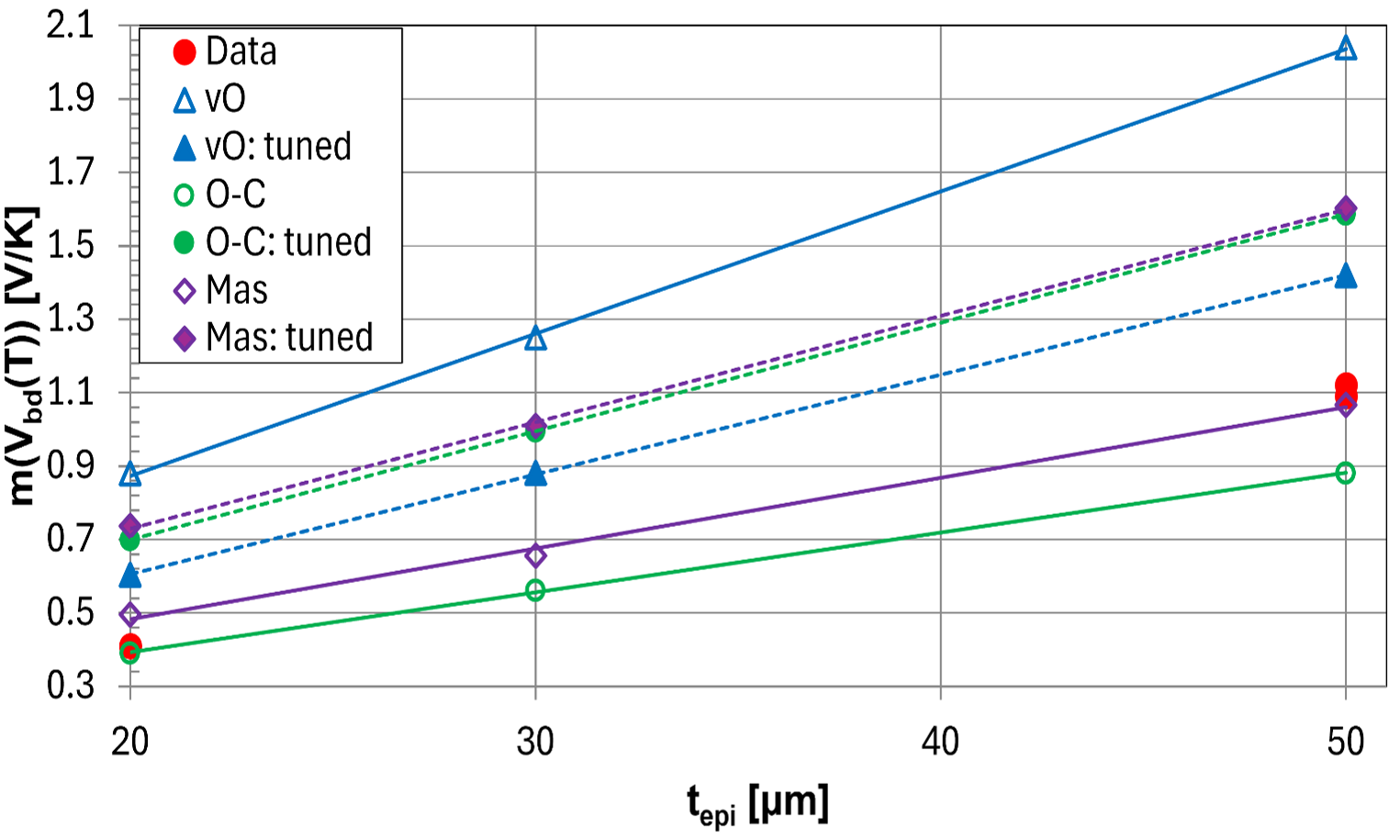}
\caption{\small Measured and simulated influence of epitaxial thickness 
on $m(V_\textrm{bd}(T))$. Simulations with optimized parameters from \cite{Rivera2023} are indicated as `tuned'. Linear fit parameters for Massey model are $(0.0193t_\textrm{epi}+0.097)~\textrm{V/K}$. 
}
\label{VbdT_t_epi}
\end{figure}
%
%

\begin{figure}[htb!]
\centering
\includegraphics[width=.6\textwidth]{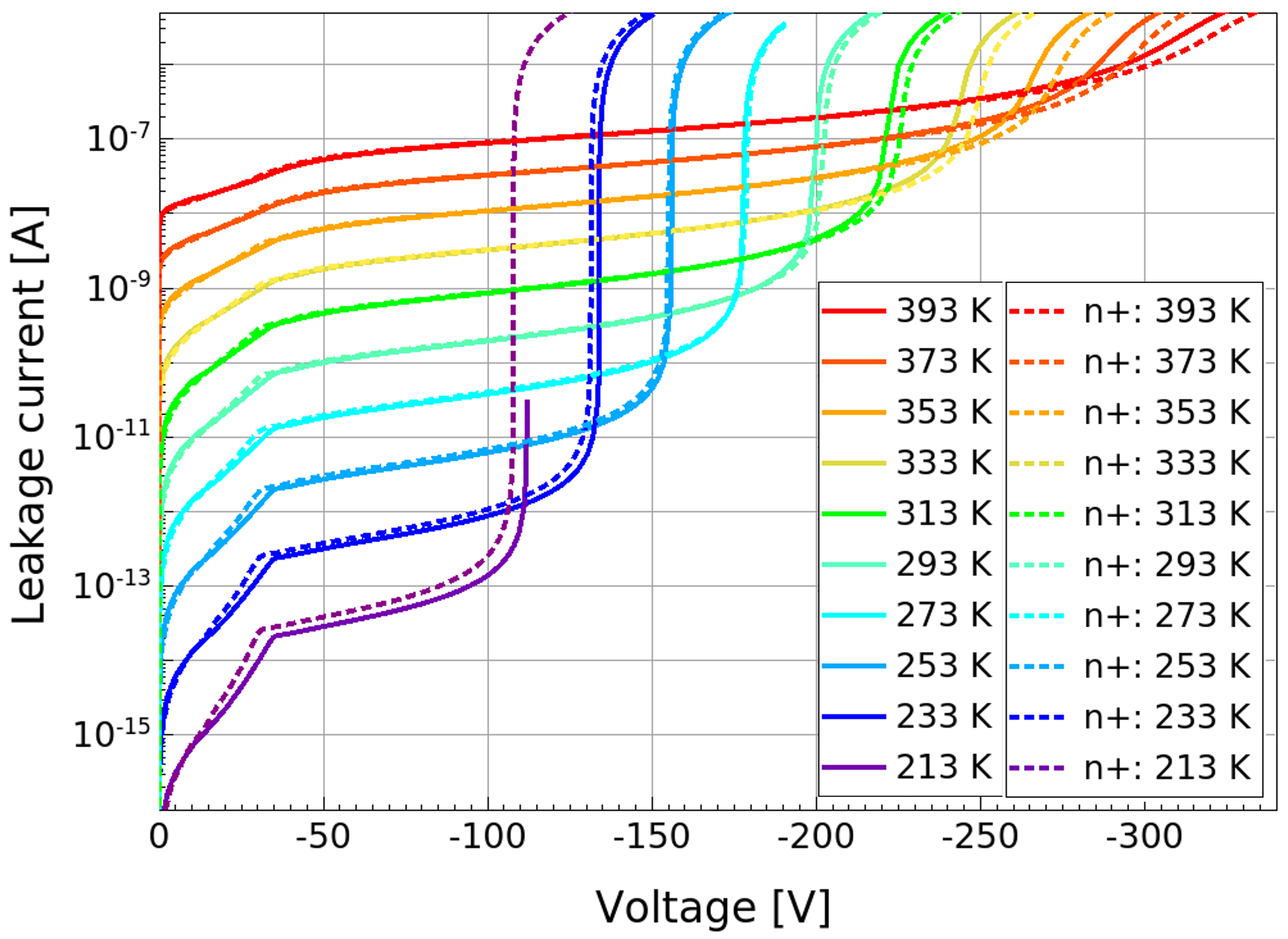}
\caption{\small Massey-model simulated leakage current as a function of $V_\textrm{bias}$ at temperatures 213--393 K for $t_\textrm{epi}=50~\mu\textrm{m}$ 
    with AC-LGAD (solid lines) and LGAD-like doping (dashed lines) at the $n$-layer. Simulation 
    for AC-LGAD at 213 K  did not converge at higher levels of $I_\textrm{leak}$. 
}

\label{IV_T_50um}
\end{figure}

The influence on $V_\textrm{bd}(T)$ from different gain layer doping profiles 
is evident in Figure~\ref{IV_T_50um}, where Massey-model simulated $V_\textrm{bd}$ values of the sensor with LGAD-like doping display stronger temperature sensitivity than the AC-LGAD in Figure~\ref{gainL30} with identical $t_\textrm{epi}=50~\mu\textrm{m}$. 
Gain layer with LGAD-like doping was generated by increasing the peak doping of the $n$-resistive layer ($N_\textrm{n}$) in Figure~\ref{gainL30} from $6.4\times10^{17}~\textrm{cm}^{-3}$ to $n^+$ layer with $N_\textrm{n}=1.0\times10^{19}~\textrm{cm}^{-3}$, while retaining the depth of the $pn$-junction. The extracted $V_\textrm{bd}(T)$-slopes in the extended $T$-range of 213--393 K for the two gain layer configurations in Figure~\ref{IV_T_50um} are
%
$m(\textrm{AC-LGAD})=1.060\pm0.016$ and $m(\textrm{LGAD})=1.108\pm0.013$ V/K. 
Thus, the value of $m$ for the 
modeled sensor with LGAD-like doping is consistent with 
both measured 50-$\mu\textrm{m}$-thick LGADs within the uncertainties in Table~\ref{BNL_Vbd_T}. 
This suggests that an accurate 
$T$-dependence modeling of 
$V_\textrm{bd}$ 
in LGADs and AC-LGADs requires dedicated gain layer tuning for each sensor type. Therefore, with 
observations from Figures~\ref{VbdT_t_epi} and~\ref{IV_T_50um} the steepest $V_\textrm{bd}(T)$-slopes 
can be expected for LGADs with thickest epi-layers.
%
%
\begin{figure}[htb!]
\centering
\includegraphics[width=.80\textwidth]{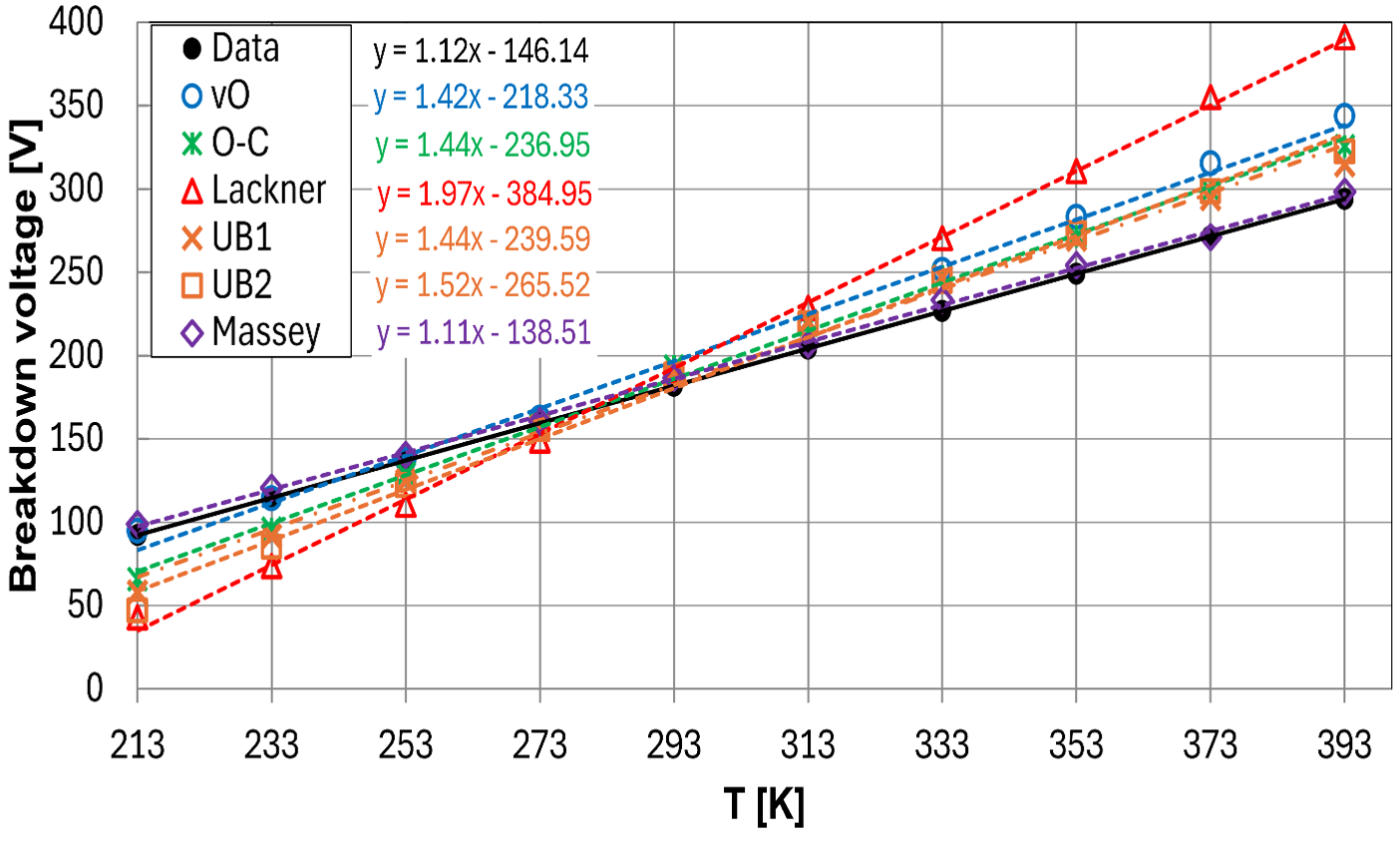}
\caption{\small Measured \cite{Farook2026} and simulated breakdown voltage as a function of temperature for 
the 50-$\upmu\textrm{m}$-thick LGAD W3058 in Table~\ref{BNL_Vbd_T}. 
The parameters of the linear fits for each dataset are displayed in the plot.}
\label{VbdT_simMeas}
\end{figure}
%

Last part of the impact-ionization model survey utilizes the fine-tuned LGAD gain-layer doping profile 
in Figure~\ref{gainL50} \cite{Farook2026}, with $N_\textrm{p}$ 
tuned as in Figure~\ref{NpIIM} for each of the six models in the study to reproduce measured $V_\textrm{bd}$ at 293 K of the 50-$\upmu\textrm{m}$-thick LGAD W3058 in Table~\ref{BNL_Vbd_T}. Comparison of $m(V_\textrm{bd}(T))$ values for $T$-range of 213--393 K between data and the six models is presented in Figure~\ref{VbdT_simMeas}.
%
%
Massey is again the sole model consistent with 
the experimentally extracted slope within the uncertainties, i.e., $1.12\pm0.01$ and $1.11\pm0.01$ V/K in data and simulation, respectively. The considerable variation between the modeled slopes, with $\Delta\overline{m}=18.7\%$, is mainly due to $m$-values of Lackner and Massey models. Thus, out of the six impact ionization models, Massey model is recommended in the modeling of temperature dependence of $V_\textrm{bd}$ in AC-LGAD and LGAD sensors with varied epitaxial thicknesses.

%
%
%
%
%
%
%
%
%
%
%

\section{Discussion} 
\label{Discussion}
The investigation at constant $T=295~\textrm{K}$ in Section~\ref{Results_295K} for either fixed AC-LGAD gain-layer doping profile or fixed $V_\textrm{bd}$ showed distinct performances and properties between all of the six models. With fixed device properties the variation of $V_\textrm{bd}$ in Figure~\ref{Vbd_NpFixed} would lead to substantially different simulated gain results at given $V_\textrm{opt}$ between 
the models (with lesser variation between Okuto, Lackner and New Bologna models). With fixed $V_\textrm{bd}$, impact ionization at 20 $\upmu\textrm{m}$ depth in the 30-$\upmu\textrm{m}$-thick AC-LGAD in Figure~\ref{2D_IIM} shows a variation of $\mathcal{O}(10^6~\textrm{cm}^{-3}\textrm{s}^{-1})$. However, this can be considered negligible for the charge collection performance between the models, with impact ionization maxima levels of $\mathcal{O}(10^{18}~\textrm{cm}^{-3}\textrm{s}^{-1})$ at the gain layer in Figure~\ref{IIM_1D}. 

Qualitative comparison to measured peak-normalized transient signal and gain in Figure~\ref{TCT_gain} indicates realistic performances from all models. Further conclusions with respect to reproducing measured gain should be carefully made, due to the potential influence on the accuracy of the simulated gain from the simplified AC-LGAD's edge-region applied in the simulation. 
%
For example, a previous study where the models were compared to 
LGAD gain data 
at 293 K, reported 
the measured gain to be underestimated by Massey and Okuto-Crowell and overestimated by van Overstraeten \cite{Rivera2023}.
%

In the investigation at 
varied temperatures in Section~\ref{Vbd_T}, Massey model displayed most accurate modeling of the evolution of $V_\textrm{bd}$, both with fixed gain-layer doping profile and varied epi-thicknesses in Figure~\ref{VbdT_t_epi} and with fixed $V_\textrm{bd}$(293 K) and $t_\textrm{epi}$ between the models in Figure~\ref{VbdT_simMeas}. This outcome is supported by 
previous studies on the $T$-evolution of gain for van Overstraeten, Okuto and Massey models, with Massey and van Overstraeten 
reported to be highly effective in modeling gain versus $V_\textrm{bias}$ 
for 50 $\upmu\textrm{m}$-thick LGADs 
at wide temperature range in 
\cite{Mandurrino2017}. Furthermore, for the simulated gain increase with lower temperature in 50-$\upmu\textrm{m}$ thickness LGADs, Massey model was reported to be the most reliable in \cite{Ferrero2021}, with satisfactory slope of gain($T$) also observed for van Overstraeten. The simulated 
$V_\textrm{bd}(T)$ results presented in Figures~\ref{VbdT_t_epi} and~\ref{VbdT_simMeas} do not support the reported effectiveness of van Overstraeten model 
in these studies. 

The optimized parameters for van Overstraeten, Okuto and Massey models in ref. \cite{Rivera2023} did not result in expected $t_\textrm{epi}$-dependence of $V_\textrm{bd}(T)$-slopes in Figure~\ref{VbdT_t_epi}. Only van Overstraeten displayed a beneficial decrease of 30\% from $m$-value with default parameters (while still remaining about 40\% steeper than expected $m$), while both Okuto and Massey had unfavorable increase of about 82\% and 50\%, respectively. Simultaneously, 
the variation between the slopes reduces substantially from about 50\% to about 4\% with optimized parameters, which is in line with the reported change in performance 
after parameter tuning \cite{Rivera2023}. The optimization of the model parameters was carried out to reproduce the measured $T$-dependence of gain in LGADs with 
active thicknesses of about $50~\upmu\textrm{m}$ 
and with two distinct $p^+$ layer configurations, shallow and deep. 
The investigation for the source of 
ineffective or negative impact on the results 
from the tuned parameters in Figure~\ref{VbdT_t_epi} is beyond the scope of this study. However, it should be noted that gain extraction in LGADs is always done below $V_\textrm{bd}$ and hence does not provide direct information for the accuracy of its modeling. This could lead to inconsistency between accurate modeling of gain($T$) and $V_\textrm{bd}(T)$ with gain-tuned parameters.

\section{Summary and conclusions}
%
A survey study of six impact ionization models --van Overstraeten-de Man, Okuto-Crowell, Lackner, University of Bologna, new University of Bologna and Massey-- was conducted for the TCAD modeling of AC-LGAD and LGAD sensors. 
Comparison at 295 K with fixed epitaxial and gain layer parameters displayed distinct values of $V_\textrm{bd}$ for all models with largest variation of about $+50\%$ for Massey, when van Overstraeten was applied for the tuning of device parameters to reproduce measured $V_\textrm{bd}$. Matching $V_\textrm{bd}$ among the models was achieved by increasing 
$N_\textrm{p}$ of the $p^+$ layer between $1.0-5.4\%$, displaying high sensitivity of $V_\textrm{bd}$ 
to varied $N_\textrm{p}$. 

Corresponding charge collection simulations at 
$V_\textrm{opt}~{\approx}~V_\textrm{bd}-15~\textrm{V}$ 
showed transient signals and gain levels qualitatively in line with AC-LGAD data for all models.
However, relative 
gain between the models with fixed $V_\textrm{bd}$ 
displayed significant variation, with New Bologna model having about 36\% lower gain than Okuto. 
This can be understood in terms of model dependent cross-influence from both peak $G_\textrm{aval}$ and electric field maxima in the proximity of gain layer's $pn$-junction. 
Increased accuracy in reproducing both $IV$- and $CV$-characteristics of an AC-LGAD at 295 K was reached with Massey model by tuning (in addition to $N_\textrm{p}$ and $N_\textrm{epi}$) 
also $\tau_\textrm{e,h}$, which demonstrated that carrier lifetimes are non-negligible tuning parameters in the modeling of 
LGAD devices.

The investigation at 
temperatures between 253 and 295 K with fixed gain-layer doping profile and varied AC-LGAD epi-thicknesses for van Overstraeten, Okuto and Massey models, 
showed Massey 
to be most accurate in the modeling of the $T$-evolution of $V_\textrm{bd}$. 
Same outcome was observed at extended $T$-range of 213--393 K for the modeled 50-$\upmu\textrm{m}$-thick LGAD with fixed $V_\textrm{bd}$(293 K) between all the six models. 
Additionally, the results 
showed that higher $N_\textrm{n}$ at $n$-layer increases temperature sensitivity of $V_\textrm{bd}$, i.e., LGAD with $n^+$ layer is more influenced by $\Delta{T}$ than AC-LGAD with $n$-resistive layer. Thus, 
an accurate $T$-dependence modeling of $V_\textrm{bd}$ 
requires dedicated gain layer tuning for each sensor type.
To conclude, out of the six surveyed impact ionization models in this study, Massey model is recommended in the modeling of temperature dependence of 
avalanche onset in AC-LGAD and LGAD sensors with varied epitaxial thicknesses.

\label{Summary}

\section*{Acknowledgements}
Authors would like to thank A. Tricoli and G. Giacomini of Brookhaven National Laboratory for sensor fabrication, as well as SIMS and electrical characterizations. 

\bibliography{mybibfile}

\newpage
\appendix
\label{Appendix}
\section{Parameters of New Bologna model}
\label{App1}
%
\begin{table*}[htb!]
\centering
\caption{Default values of the parameters in Eq.~\ref{eq_Unibo2_1} for electrons and holes \cite{UniBo2_2002,SentDevUG}. 
}
\label{table_HGCAL}
\begin{tabular}{|c|c|c|}
\hline
\multirow{2}{*}{{\bf {\small Parameter}}} & \multicolumn{2}{c|}{{\bf {\small Default value}}}\\[0.9mm]
\cline{2-3}
{ } & {\bf {\small Electrons}} & {\bf {\small Holes}}\\%
\hline
{\small $a_0$} & {\small $4.65403~\textrm{V}$} & {\small $2.26018~\textrm{V}$}\\%
\hline
{\small $a_1$} & {\small $-8.76031\times10^{-3}~\textrm{V}$} & {\small $0.0134001~\textrm{V}$}\\%
\hline
{\small $a_2$} & {\small $1.34037\times10^{-5}~\textrm{V}$} & {\small $-5.87724\times10^{-6}~\textrm{V}$}\\%
\hline
{\small $a_3$} & {\small $-2.75108\times10^{-9}~\textrm{V}$} & {\small $-1.14021\times10^{-9}~\textrm{V}$}\\%
\hline
{\small $b_0$} & {\small $-0.128302~\textrm{V}$} & {\small $0.058547~\textrm{V}$}\\%
\hline
{\small $b_1$} & {\small $4.45552\times10^{-3}~\textrm{V}$} & {\small $-1.95755\times10^{-4}~\textrm{V}$}\\%
\hline
{\small $b_2$} & {\small $-1.0866\times10^{-5}~\textrm{V}$} & {\small $2.44357\times10^{-7}~\textrm{V}$}\\%
\hline
{\small $b_3$} & {\small $9.23119\times10^{-9}~\textrm{V}$} & {\small $-1.33202\times10^{-10}~\textrm{V}$}\\%
\hline
{\small $b_4$} & {\small $-1.82482\times10^{-12}~\textrm{V}$} & {\small $2.68082\times10^{-14}~\textrm{V}$}\\%
\hline
{\small $b_5$} & {\small $-4.82689\times10^{-15}~\textrm{V}$} & {\small 0}\\%
\hline
{\small $b_6$} & {\small $1.09402\times10^{-17}~\textrm{V}$} & {\small 0}\\%
\hline
{\small $b_7$} & {\small $-1.24961\times10^{-20}~\textrm{V}$} & {\small 0}\\%
\hline
{\small $b_8$} & {\small $7.55584\times10^{-24}~\textrm{V}$} & {\small 0}\\%
\hline
{\small $b_9$} & {\small $-2.28615\times10^{-27}~\textrm{V}$} & {\small 0}\\%
\hline
{\small $b_{10}$} & {\small $2.73344\times10^{-31}~\textrm{V}$} & {\small 0}\\%
\hline
{\small $c_0$} & {\small $7.76221\times10^3~\textrm{V}\textrm{cm}^{-1}$} & {\small $1.95399\times10^4~\textrm{V}\textrm{cm}^{-1}$}\\%
\hline
{\small $c_1$} & {\small $25.18888~\textrm{V}\textrm{cm}^{-1}$} & {\small $-104.441~\textrm{V}\textrm{cm}^{-1}$}\\%
\hline
{\small $c_2$} & {\small $-1.37417\times10^{-3}~\textrm{V}\textrm{cm}^{-1}$} & {\small $0.498768~\textrm{V}\textrm{cm}^{-1}$}\\%
\hline
{\small $c_3$} & {\small $1.59525\times10^{-4}~\textrm{V}\textrm{cm}^{-1}$} & {\small 0}\\%
\hline
{\small $d_0$} & {\small $7.10481\times10^5~\textrm{V}\textrm{cm}^{-1}$} & {\small $2.07712\times10^6~\textrm{V}\textrm{cm}^{-1}$}\\%
\hline
{\small $d_1$} & {\small $3.98594\times10^{3}~\textrm{V}\textrm{cm}^{-1}$} & {\small $993.153~\textrm{V}\textrm{cm}^{-1}$}\\%
\hline
{\small $d_2$} & {\small $-7.19956~\textrm{V}\textrm{cm}^{-1}$} & {\small $7.77769~\textrm{V}\textrm{cm}^{-1}$}\\%
\hline
{\small $d_3$} & {\small $6.96431\times10^{-3}~\textrm{V}\textrm{cm}^{-1}$} & {\small 0}\\%
\hline
\end{tabular}
\end{table*}
%


\end{document}